\pdfoutput=1
\documentclass[11pt]{article}
\usepackage[T1]{fontenc}
\usepackage[utf8]{inputenc}
\usepackage[margin=1in]{geometry}
\usepackage{amsmath,amssymb,amsthm,mathtools}
\usepackage{enumitem}
\usepackage{microtype}
\usepackage[dvipsnames]{xcolor}
\usepackage{tikz}
\usepackage{fontawesome5}
\usetikzlibrary{arrows.meta,positioning,calc}
\usepackage[colorlinks=true,linkcolor=MidnightBlue,citecolor=MidnightBlue,urlcolor=MidnightBlue]{hyperref}
\usepackage{aliascnt}
\usepackage[capitalize,nameinlink]{cleveref}
\hypersetup{pdfauthor={Karl Bringmann and Egor Gorbachev}}

\hypersetup{pdftitle={Rectangular \texorpdfstring{$k$}{k}-Wise Matrix Multiplication, Triangle Listing, and Unified Fine-Grained Refutations}}

\newtheorem{theorem}{Theorem}[section]
\newcommand{\sharedtheorem}[4]{%
  \newaliascnt{#1}{theorem}%
  \theoremstyle{#4}\newtheorem{#1}[#1]{#2}%
  \aliascntresetthe{#1}%
  \crefname{#1}{#2}{#3}}
\sharedtheorem{lemma}{Lemma}{Lemmas}{plain}
\sharedtheorem{corollary}{Corollary}{Corollaries}{plain}
\sharedtheorem{definition}{Definition}{Definitions}{definition}
\theoremstyle{plain}
\usepackage{thmtools}

\DeclareMathOperator{\MM}{MM}
\DeclareMathOperator{\polylog}{polylog}
\newcommand{\Oh}{\mathcal{O}}
\newcommand{\tO}{\widetilde \Oh}
\newcommand{\tOh}{\tO}
\newcommand{\Z}{\mathbb Z}
\newcommand{\Fam}{\mathcal A}
\newcommand{\Cand}{\mathcal C}
\newcommand{\bits}{\{0,1\}}
\newcommand{\eps}{\varepsilon}
\newcommand{\set}[1]{\{#1\}}
\def\dd{\mathinner{.\,.}}
\newcommand{\fragmentco}[2]{[#1\dd #2)}
\newcommand{\fragmentcc}[2]{[#1\dd #2]}

\newcommand{\subw}{\textup{subw}}

\title{Rectangular $k$-Wise Matrix Multiplication, Triangle Listing, \\ and Unified Fine-Grained Refutations}
\newcommand{\emailicon}[1]{\href{mailto:#1}{\footnotesize\faEnvelope[regular]}}
\author{Karl Bringmann~\emailicon{karl.bringmann@inf.ethz.ch}\\ETH Z\"urich
\and Egor Gorbachev~\emailicon{peltorator@pm.me}\\ETH Z\"urich}
\date{}

\begin{document}
\maketitle

\begin{abstract}

The classic algorithmic tool \emph{rectangular matrix multiplication} multiplies an $n \times n^\alpha$ matrix with an $n^\alpha \times n$ matrix in time $\tOh(n^2)$ for some $\alpha > 0$ [Coppersmith~'82].
  We present an analogue for a natural $k$-dimensional generalization of matrix multiplication, called \emph{$k$-wise matrix product} in the literature. Our \emph{rectangular $k$-wise matrix multiplication} computes the $k$-wise matrix product on outer dimensions~$n$ and inner dimension $n^{\alpha_k}$ in time $\tOh(n^k)$, for some constant $\alpha_k > 0$.

  As our main application, we design an algorithm for listing triangles in an $m$-edge graph in time $\tOh(m^{1.49999} + t)$, where $t$ is the number of triangles. This is near-optimal if $t \ge m^{1.49999}$. No algorithm with running time $\Oh(m^{3/2-\eps} + t^{1+o(1)})$ for any $\eps > 0$ was known prior to our work.
  We also generalize this result to listing cliques and hypercliques.

  Several fine-grained hypotheses have recently been refuted, including
  the Exact Triangle Hypothesis (and thus also the 3SUM, APSP, Min-Plus Convolution, and Weighted $k$-Clique Hypotheses) [Alman, Vassilevska Williams~'26] as well as the Hyperclique Hypothesis (and thus also the Max-3-SAT and $k$-AP Hypotheses) [Fischer~'26; Alman, Li, Pant, Pratt, Williams~'26; Chan, Itakura, Ma, Yu~'26]. We unify and simplify these results: both families of refutations follow from rectangular $k$-wise matrix multiplication.

  We solve rectangular $k$-wise matrix multiplication by a reduction from $k$-wise to $(k-1)$-wise, so for $k=3$ it is a reduction from $3$-wise matrix multiplication to classic rectangular matrix multiplication. The algorithm is surprisingly simple, and uses cancellation tricks similar to those in the mentioned refutations. The Triangle Listing result follows from a reduction turning a problem with a sparsity constraint into a dense problem with one more dimension, so Triangle Listing is reduced to rectangular $3$-wise matrix multiplication.
\end{abstract}

\section{Introduction}\label{sec:intro}

Fast matrix multiplication is the backbone of many algorithms in theoretical computer science. A~particularly important variant is \emph{rectangular matrix multiplication}, which for some $\alpha > 0$ multiplies an $n \times n^\alpha$ matrix with an $n^\alpha \times n$ matrix in time $\tOh(n^2)$.\footnote{Throughout, we write $\tOh(T) \coloneqq \bigcup_{c \ge 0} \Oh(T \log^c T)$.} This was shown for $\alpha \approx 0.172$ in a seminal work by Coppersmith~\cite{Coppersmith82}, see also~\cite{Williams11} for implementation details.
Later work further improved $\alpha$ at the cost of relaxing the running time to $n^{2+o(1)}$~\cite{Coppersmith97,Gall12,GallU18,
WilliamsXXZ24}, culminating in the recently claimed $\alpha = 1/2$~\cite{OpenAI26a,AmanovBZ26,Uznanski26}, as well as a claimed lower bound ruling out $\alpha > 1/2$ in the arithmetic circuit model~\cite{OpenAI26c,Vassilevska26}.
Rectangular matrix multiplication has found a wealth of applications, such as for sparse matrix multiplication (e.g.~\cite{YusterZ04,AbboudBFK24}), shortest paths problems (e.g.~\cite{Zwick02,AlonY07,ShapiraYZ11,DoryFKNWV24}), problems related to linear programming (e.g.~\cite{CohenLS19,LeeSZ19,Brand20,Jiang0WZ21,
HuangJ0T022}), and many more (e.g.~\cite{DemetrescuI05,KaplanSV06,CzumajKL07,
SankowskiM10}).

\subsection{Rectangular \texorpdfstring{\boldmath$k$}{k}-wise matrix multiplication}

We present an analogue of rectangular matrix multiplication for a natural $k$-dimensional setting, which is known as \emph{$k$-wise matrix product} and defined as follows.
The $3$-wise matrix product takes as input $3$-dimensional tensors $X \in \mathbb{R}^{n_1 \times n_2 \times n_4}, Y \in \mathbb{R}^{n_1 \times n_3 \times n_4}$, and $Z \in \mathbb{R}^{n_2 \times n_3 \times n_4}$ and computes $T \in \mathbb{R}^{n_1 \times n_2 \times n_3}$ defined by
\[ T[i,j,k] = \sum_{\ell\in [n_4]}X[i,j,\ell] \cdot Y[i,k,\ell] \cdot Z[j,k,\ell]. \]

Analogously, the $k$-wise matrix product takes as input $X^q \in \mathbb{R}^{n_1 \times \dots \times n_{q-1} \times n_{q+1} \times \dots \times n_{k+1}}$ for $q=1,\ldots,k$ and computes $T \in \mathbb{R}^{n_1 \times \dots \times n_k}$ defined by
\[ T[i_1,\ldots,i_k] = \sum_{\ell \in [n_{k+1}]} \prod_{q=1}^k X^q[i_1,\ldots,i_{q-1},i_{q+1},\ldots,i_k,\ell]. \]

We say that this operation has \emph{shape} $(\hat n_1,\ldots,\hat n_{k+1})$ if $n_q \le \hat n_q$ for all $q \in [k+1]$.
The operation was introduced and studied from an algebraic perspective in~\cite{MesnerB90,GnangER11,Gnang15}.
The name $k$-wise matrix product originated in the algorithms literature, see~\cite{LincolnWW18,BringmannS21,AlmanLPPW26}.
The $k$-wise matrix product is closely connected to $(k+1)$-hyperclique. In particular, one of the recent refutations of the Hyperclique Hypothesis actually proves a \emph{$k$-wise analogue of fast matrix multiplication}: $k$-wise matrix product of shape $(n,\ldots,n)$ can be computed in time $\Oh(n^{k+1-\eps_k})$ for some constant $\eps_k > 0$~\cite{AlmanLPPW26}.

We present a \emph{$k$-wise analogue of rectangular matrix multiplication}:

\begin{theorem}[Rectangular $k$-wise matrix multiplication] \label{thm:rect_k_wise_mm}
  For every $k \ge 2$ there exists $\alpha_k > 0$ such that $k$-wise matrix product of shape $(n,\ldots,n,n^{\alpha_k})$ can be computed in time $\tOh(n^k)$.

  Specifically, $3$-wise matrix product of shape $(n,n,n,n^{1/1536})$ can be computed in time $\tOh(n^{3})$, and $3$-wise matrix product of shape $(n,n,n,n^{1/15})$ can be computed in time $n^{3+o(1)}$.

\end{theorem}

\begin{figure}[p]
\centering
\begin{tikzpicture}[
  font=\footnotesize,
  box/.style={draw=black!55, rounded corners=2pt, align=center, text width=3.3cm,
              inner sep=3pt, minimum height=1.05cm, fill=white},
  tool/.style={box, fill=MidnightBlue!8, draw=MidnightBlue!80!black, thick},
  core/.style={tool, text width=4.7cm, very thick, inner sep=5pt, font=\small},
  new/.style={fill=orange!22, draw=orange!70!black},
  arr/.style={-{Stealth[length=5pt]}, semithick, draw=black!70},
  bigarr/.style={-{Stealth[length=7pt]}, thick, draw=MidnightBlue!80!black},
  spec/.style={densely dashed, draw=black!45},
  lab/.style={font=\scriptsize, inner sep=1.5pt, fill=white},
  narrow/.style={box, text width=2.4cm}
]
\def\xa{-6.45}\def\xb{-2.5}\def\xc{2.5}\def\xd{6.45}

\node[core] (C) at (\xc+0.35,0) {\textbf{Rectangular $3$-wise}\\ \textbf{Matrix Multiplication}\\[3pt]
  {\footnotesize shape $(n,n,n,n^{1/15})$ in $n^{3+o(1)}$\\ shape $(n,n,n,n^{1/1536})$ in $\tO(n^3)$\\ (Thm.~\ref{thm:rect_k_wise_mm})}};
\node[tool, text width=3.1cm] (KW) at (\xb,0) {Rectangular $k$-wise\\ Matrix Multiplication\\ shape $(n,\dots,n,n^{\alpha_k})$\\ in $\tO(n^k)$ (Thm.~\ref{thm:rect_k_wise_mm})};

\node[box] (HCg) at (\xb,3.1) {$k$-Hyperclique,\\ $h$-uniform\\ $\Oh(n^{k-\eps_{k,h}})$ (Cor.~\ref{cor:hyperclique})};
\node[box] (HCf) at (\xc,3.1) {$4$-Hyperclique,\\ $3$-uniform\\ $\Oh(n^{3.8403})$ (Cor.~\ref{cor:hyperclique})};
\node[narrow] (APg) at (\xa,3.1) {$k$-AP\\ $\Oh(N^{2-\eps_k})$};
\node[narrow] (APf) at (\xd,3.1) {$4$-AP\\ $\Oh(N^{1.9202})$};
\node[box] (SAT) at (\xd,5.1) {Max-3-SAT\\ $\Oh(2^{0.9601n})$};

\node[box,new] (HL) at (\xb,-3.1) {$k$-Hyperclique Listing,\\ $h$-uniform\\ $\tO(n^{(1-\eps_h)k}+t)$ (Thm.~\ref{thm:hyperclique-listing-intro})};
\node[box,new] (TL) at (\xc,-3.1) {Triangle Listing\\ $\tO(n^{2.9994}+t)$\\ $\tO(m^{1.49992}+t)$\\ (Thm.~\ref{thm:listing})};
\node[narrow,new] (KL) at (\xd,-3.1) {$k$-Clique Listing\\ $\tO(n^{(1-\eps)k}+t)$\\ (Thm.~\ref{thm:hyperclique-listing-intro})};

\node[box,new] (EKH) at (\xb,-5.5) {Exact $k$-Hyperclique,\\ $h$-uniform\\ $\Oh(n^{k-\eps_{k,h}})$ (Thm.~\ref{thm:weighted})};
\node[box] (ET) at (\xc,-5.5) {Exact Triangle\\ $\Oh(n^{3-\eps})$ (Thm.~\ref{thm:exact})};
\node[box,new] (MPK) at (\xb,-7.7) {$h$-Wise\\ Min-Plus Product\\ $\Oh(n^{h+1-\eps_h})$ (Thm.~\ref{thm:weighted})};
\node[box] (APSP) at (\xc,-7.7) {APSP $\equiv$\\ Min-Plus Product\\ $\Oh(n^{3-\eps})$};
\node[box,new] (MWK) at (\xb,-10.05) {Minimum-Weight\\ $k$-Hyperclique,\\ $h$-uniform\\ $\Oh(n^{k-\eps_{k,h}})$ (Thm.~\ref{thm:weighted})};
\node[narrow] (ZK) at (\xd,-5.5) {Zero-Weight\\ $k$-Clique\\ $\Oh(n^{(1-\eps)k})$};
\node[box] (TS) at (\xd,-7.0) {3SUM\\ $\Oh(n^{2-\eps})$};
\node[box] (CONV) at (\xd,-9.35) {Min-Plus\\ Convolution\\ $\Oh(n^{2-\eps})$};
\node[box] (MK) at (\xc,-10.05) {Minimum-Weight\\ $k$-Clique\\ $\Oh(n^{(1-\eps)k})$};

\draw[bigarr] (C) -- node[lab,above] {\S\ref{app:higher}} (KW);
\draw[bigarr] (KW) -- node[lab,left] {split $V_k$} (HCg);
\draw[bigarr] (KW) -- node[lab,left] {\S\ref{app:hyperclique-listing}} (HL);
\draw[bigarr] (C.north -| HCf) -- node[lab,right] {\S\ref{sec:shy}} (HCf);
\draw[bigarr] (C.south -| TL) -- node[lab,right] {\S\ref{sec:listing}} (TL);

\draw[arr] (HCg) -- node[lab,above] {\cite{DudekFGJKMR26}} (APg);
\draw[arr] (HCf) -- node[lab,above] {\cite{DudekFGJKMR26}} (APf);
\draw[arr] (HCf) -- node[lab,above left] {\cite{LincolnWW18,AlmanLPPW26}} (SAT);

\draw[arr] (TL) -- node[lab,above,align=center] {\cite{NesetrilP85}\\ \S\ref{app:hyperclique-listing}} (KL);
\draw[arr] (TL) -- node[lab,right] {\cite{WilliamsX20,BringmannG25}, \S\ref{sec:consequences}} (ET);
\draw[arr] (ET) -- node[lab,above] {\cite{NesetrilP85}} (ZK);
\draw[arr] (ET) -- node[lab,below left,pos=0.6] {\cite{ChanH20,WilliamsW13}} (TS);
\draw[arr] (ET) -- node[lab,left] {\cite{FischerM71,WilliamsW13,WilliamsW18}} (APSP);
\draw[arr] (TS) -- node[lab,right] {\cite{BackursIS17,CyganMWW19}} (CONV);
\draw[arr] (APSP) -- node[lab,below left,pos=0.4] {\cite{BremnerCDEHILPT14}} (CONV);
\draw[arr] (APSP) -- node[lab,left] {\cite{NesetrilP85}} (MK);

\draw[arr] (HL) -- node[lab,left] {\S\ref{app:weighted}} (EKH);
\draw[arr] (EKH) -- node[lab,left] {\S\ref{app:weighted}} (MPK);
\draw[arr] (MPK) -- node[lab,left] {\S\ref{app:weighted}} (MWK);

\draw[spec] (HCg) -- node[lab,align=center] {$k{=}4$\\ $h{=}3$} (HCf);
\draw[spec] (HL) -- node[lab,align=center] {$k{=}3$\\ $h{=}2$} (TL);
\draw[spec] (EKH) -- node[lab,align=center] {$k{=}3$\\ $h{=}2$} (ET);
\draw[spec] (MPK) -- node[lab] {$h{=}2$} (APSP);
\draw[spec] (MWK) -- node[lab] {$h{=}2$} (MK);
\end{tikzpicture}
\caption{Consequences of rectangular $k$-wise matrix multiplication.
An arrow $A \to B$ means that the result for $B$ is derived from the result for $A$, by the cited reduction or in the indicated section.
The left half concerns $k$-hypercliques in $h$-uniform hypergraphs for general $k>h$, and dashed lines connect problems to their special cases in the right half.
The results in blue and orange boxes are new.
For the problems in white boxes, the corresponding hypotheses had already been refuted: the Hyperclique Hypothesis, and with it the Max-3-SAT and $k$-AP Hypotheses, by~\cite{Fischer26,AlmanLPPW26,ChanIMY26a} (top), and the Exact Triangle Hypothesis, and with it the 3SUM, APSP, Min-Plus Convolution, and Weighted $k$-Clique Hypotheses, by~\cite{AlmanW26} (bottom right).
Our bound for $3$-uniform $4$-Hyperclique improves the previous ones.}
\label{fig:overview}
\end{figure}
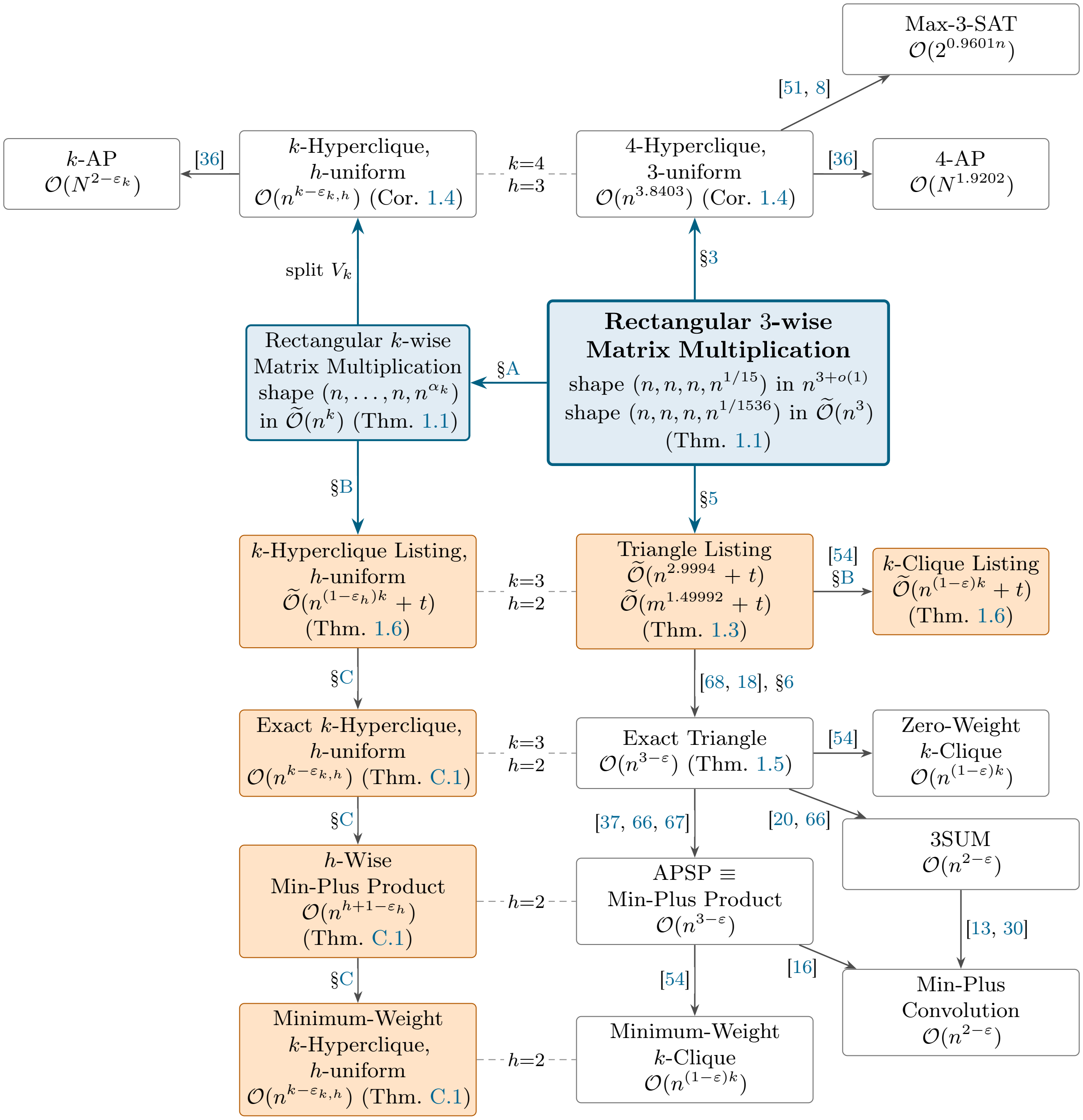

Note that the output $T$ has $n^k$ entries, so the running time is near-linear in the output size and thus near-optimal.
Also note that for $k=2$ this is the same as rectangular matrix multiplication~\cite{Coppersmith82}, since $2$-wise matrix product is the same as standard matrix product (except for swapping the indices in matrix $X^1$).
For $k \ge 3$ the result is new and a natural analogue.
See \cref{fig:overview} for an illustration of how this theorem relates to the other results presented in this paper.

\paragraph{Techniques.}
We prove this theorem by a reduction from $k$-wise to $(k-1)$-wise. Due to the cumbersome notation for larger $k$, we first present the result for $k=3$, where it is really simple.
The algorithm uses cancellation tricks similar to those of recent hyperclique algorithms~\cite{Fischer26,AlmanLPPW26,ChanIMY26a}.
Hash the index pairs $[n_1] \times [n_2]$ into buckets.
By sharing computation between pairs $(i, j)$ from the same bucket~$\mathcal{B}$, we compute the following generalized sum:
\[
    S[i,j,k] \coloneqq \sum_{\ell \in [n_4]} \left(\sum_{(i', j') \in \mathcal{B}} X[i',j',\ell] \cdot Y[i',k,\ell] \right) \cdot Z[j,k,\ell],
\]
for every triple $(i, j, k)$.
This sum contains the required terms for $(i', j') = (i, j)$, but adds other pairs $(i', j') \neq (i, j)$ compared to $T[i,j,k]$.
By choosing an appropriate hash function, we ensure that every $j$ meets only a small number of $i'$ among pairs $(i', j') \neq (i, j)$ over all hash buckets involving $j$; we call such a hash function ``shy''.
This property makes the excess pairs very structured, so they can be efficiently corrected for.

\subsubsection{Balanced \texorpdfstring{$3$}{3}-wise matrix multiplication}

For $k$-wise matrix product of shape $(n,\ldots,n)$, \cref{thm:rect_k_wise_mm} yields an $\tOh(n^{k+1-\alpha_k})$-time algorithm by splitting the last part into groups of size $n^{\alpha_k}$; this recovers the $k$-wise analogue of fast matrix multiplication of~\cite{AlmanLPPW26}. In particular, $3$-wise matrix product of shape $(n,n,n,n)$ is in time $n^{4-1/15+o(1)}$ by \cref{thm:rect_k_wise_mm}. By a more direct application of our techniques, we improve this running time to $\Oh(n^{3.8403})$. This gives a quite simple algorithm with a reasonable speedup over the na\"ive baseline $\Oh(n^4)$. Time $\Oh(n^{4-\eps})$ for a non-explicit constant $\eps > 0$ was first achieved in~\cite{AlmanLPPW26}.

\begin{theorem}\label{thm:balanced}
    The $3$-wise matrix product of shape $(n,n,n,n)$ can be computed in time $\Oh(n^{3.8403})$.
\end{theorem}

\subsection{Triangle Listing}

A triangle in a graph is a triple of vertices that are all pairwise adjacent. Algorithms for finding triangles have been extensively studied for many decades.
We consider the Triangle Listing problem, where the task is to compute all triangles of a given graph. The running time is analyzed in terms of the number of vertices $n$, the number of edges $m$, and the number of triangles $t$. A classic algorithm by Itai and Rodeh~\cite{ItaiR78} solves Triangle Listing in time $\Oh(m^{3/2}) = \Oh(m^{3/2} + t)$. Further work~\cite{WilliamsW18,BjorklundPWZ14} led to the BPVWZ algorithm that runs in time $(m^{2\omega/(\omega+1)} + m^{3(\omega-1)/(\omega+1)} t^{(3-\omega)/(\omega+1)})^{1+o(1)}$~\cite{BjorklundPWZ14}, where $\omega$ is the exponent of matrix multiplication; for $\omega = 9/4$~\cite{OpenAI26a,OpenAI26c} this evaluates to $(m^{18/13} + m^{15/13} t^{3/13})^{1+o(1)}$.
No algorithm for Triangle Listing with running time $\tOh(m^{3/2 - \eps} + t)$ for any $\eps > 0$ was known prior to our work; in fact such an algorithm was ruled out under the 3SUM Hypothesis~\cite{Patrascu10,WilliamsX20,BringmannG25}.
After the recent refutation of the 3SUM Hypothesis~\cite{AlmanW26}, such a running time became a possibility. Indeed, we present the first Triangle Listing algorithm achieving this running time:

\begin{theorem}\label{thm:listing}
Triangle Listing can be solved deterministically in each of the following time bounds:
\begin{itemize} \setlength\itemsep{0em}
\item (parameter $n$, subpolynomial overhead:) $n^{135/46+o(1)}+t^{1+o(1)} \subseteq\Oh\bigl(n^{2.935}+t^{1+o(1)}\bigr)$,
\item (parameter $n$, polylogarithmic overhead:) $\tO\bigl(n^{13824/4609}+t\bigr) \subseteq\tO\bigl(n^{2.9994}+t\bigr)$,
\item (parameter $m$, subpolynomial overhead:) $m^{270/181+o(1)}+t^{1+o(1)} \subseteq\Oh\bigl(m^{1.492}+t^{1+o(1)}\bigr)$, and
\item (parameter $m$, polylogarithmic overhead:) $\tO\bigl(m^{27648/18433}+t\bigr) \subseteq\tO\bigl(m^{1.49992}+t\bigr)$.
\end{itemize}
\end{theorem}

Combining this with a recent enumeration-to-listing reduction~\cite[Theorem~8]{BringmannFW26} yields an algorithm that enumerates all triangles in $\Oh\bigl(m^{1.49992}\bigr)$ preprocessing time and polylogarithmic delay.

A hypothesis by Kopelowitz and Vassilevska Williams~\cite[Hypothesis~8]{KopelowitzW20} postulated that Triangle Listing requires time at least $t^{1/3} m^{1-o(1)}$.
This was a natural hypothesis at the time, as the BPVWZ algorithm would run in time $(m^{4/3}+mt^{1/3})^{1+o(1)}$ if $\omega$ was $2$.
Our result refutes their hypothesis, and shows that the BPVWZ algorithm is not optimal, for large $t$. Indeed, for $t = \Theta(m^{3/2 - 1/100})$ Kopelowitz and Vassilevska Williams' hypothesis postulated a lower bound of $m^{3/2 - 1/300 - o(1)}$, and the BPVWZ algorithm requires at least this running time, while \cref{thm:listing} takes time $\Oh(m^{1.492}) = \Oh(m^{3/2 - 1/125})$.

Listing triangles can be generalized to listing other fixed subgraphs. In the Colored $H$-Subgraph Listing problem, given an $H$-colored (i.e., $|H|$-partite) $m$-edge host graph $G$, the task is to list all $H$-copies in $G$ that respect the coloring. State-of-the-art algorithms solve this problem in time $\tOh(m^{\subw(H)} + t)$~\cite{KhamisNS17,KhamisNS25,KhamisNS26,KhamisC26}, where $\subw(H)$ is the submodular width of $H$~\cite{Marx13}. In particular, the triangle has submodular width $3/2$. Prior to our work, for no pattern graph $H$ a listing algorithm in time $\tOh(m^{\subw(H) - \eps} + t)$ was known. Our Triangle Listing algorithm is the first such example.

\paragraph{Techniques.}
The result follows from a general reduction that turns a sparsity constraint into an additional small dimension.
For Triangle Listing, the sparsity constraint comes from the number of triangles $t$, and adding an additional small dimension results in an instance of rectangular $3$-wise matrix multiplication, which we solve by \cref{thm:rect_k_wise_mm}.
In more detail, consider the $n \times n \times n$ grid of vertex triples. At level $\ell$ we partition this grid into boxes of sidelength $n/2^\ell$, and determine all boxes that contain a triangle. At the bottom level, this means that we found all $t$ triangles. At the top level $\ell = 0$, we can achieve this goal by a single matrix product. At an intermediate level, by splitting the at most $t$ nonempty boxes of the previous level in half along each coordinate, we have up to~$8t$ candidates on the current level.
We need to decide which of these candidates actually contain a triangle.
By hashing into a smaller grid of sidelength $\Oh(t^{1/3})$ and repeating $\Oh(\log n)$ times, we ensure that each candidate does not collide with any other at least once. Naively, this hashing does not work, as it only avoids collisions of triangles, not of vertices, so it cannot ensure picking three edges with consistent endpoints forming a triangle. To circumvent this issue, we encode all necessary information needed to ``decode'' a triangle into a new fourth dimension. Each edge is replaced by a hyperedge containing this new auxiliary part. For sufficiently large $t$ close to~$n^3$, the new part is sufficiently small so that rectangular $3$-wise matrix multiplication is applicable.

This runs in time $\tOh(n^{3-\eps} + t)$, and a standard high-degree-low-degree argument turns this into time $\tOh(m^{3/2-\eps'} + t)$. Standard derandomization techniques make this reduction deterministic.

\subsection{Unifying fine-grained refutations}

Over the past few months, a remarkable number of central hypotheses in fine-grained complexity have been refuted, including the Exact Triangle Hypothesis (and thus also the 3SUM, APSP, Min-Plus Convolution, and Weighted $k$-Clique Hypotheses)~\cite{AlmanW26}, the Exponential Time Hypothesis (and thus also the Strong Exponential Time Hypothesis)~\cite{OpenAI26b,Anthropic26}, the $k$-SUM Hypothesis for odd $k$~\cite{ChanIMY26}, the Hyperclique Hypothesis (and thus also the Max-3-SAT and $k$-AP Hypotheses)~\cite{Fischer26,AlmanLPPW26,ChanIMY26a}, and the $k$-Clique Hypothesis~\cite{WilliamsZ26}.

These refutations all use algebraic cancellation tricks as a new ingredient, but they also have many differences.
In this paper, we find a common refutation of two families:
Rectangular $k$-wise matrix multiplication recovers the refutations of the Exact Triangle family and the Hyperclique family, as we discuss in more detail below. Our algorithm is short, and arguably simpler than each of the known refutations.

\subsubsection{Refutation of the Hyperclique Hypothesis}

As a direct application, rectangular $k$-wise matrix multiplication recovers the recent refutation of the Hyperclique Hypothesis~\cite{Fischer26,AlmanLPPW26,ChanIMY26a}.
Specifically, in the $(k,h)$-Hyperclique problem for a given $h$-uniform hypergraph $G$ that is $k$-partite with parts $V_1,\ldots,V_k$, the task is to decide whether there exists a tuple $(v_1,\ldots,v_k) \in V_1 \times \dots \times V_k$ such that every $h$ vertices among $v_1,\ldots,v_k$ form a hyperedge in~$G$.
We say that the problem has \emph{shape} $(n_1,\ldots,n_k)$ if $|V_i| \le n_i$ for all $i \in [k]$.
For shape $(n,\ldots,n)$ the problem can naively be solved in time $\Oh(n^k)$, and the recent refutations of the Hyperclique Hypothesis improve this running time to $\Oh(n^{k-\eps_k})$ for some constant $\eps_k > 0$~\cite{Fischer26,AlmanLPPW26,ChanIMY26a}.
\cref{thm:rect_k_wise_mm} and \cref{thm:balanced} immediately yield the following results:

\begin{corollary}\label{cor:hyperclique}
	For $k \ge 3$, the $(k,k-1)$-Hyperclique problem for shape $(n,\ldots,n,n^{\alpha_{k-1}})$ can be solved in time $\tOh(n^{k-1})$. For shape $(n,\ldots,n)$ it can be solved in time $\tOh(n^{k-\alpha_{k-1}})$ (which recovers the refutation of the Hyperclique Hypothesis~\cite{Fischer26,AlmanLPPW26,ChanIMY26a}).
	Moreover, $(4,3)$-Hyperclique of shape $(n,n,n,n)$ can be solved in time $\Oh(n^{3.8403})$.
\end{corollary}

Here the second result follows from the first by splitting the last part into groups of size $n^{\alpha_{k-1}}$.
The time $\Oh(n^{3.8403})$ of the third result improves over the running times $\Oh(n^{3.957})$ of~\cite{ChanIMY26a} and $\Oh(n^{3.9583})$ of~\cite{Fischer26}.\footnote{The paper~\cite{AlmanLPPW26} does not provide explicit constants.}
Further implications are as follows.

\begin{itemize} \setlength\itemsep{0em}

\item \emph{Smaller arity:}
For smaller arity the running time can be further improved. For example, $(k,3)$-Hyperclique can be solved in time $\Oh(n^{k-0.1597 \cdot \lfloor k/4\rfloor})$, by fixing the vertices in $k\bmod 4$ parts, grouping the remaining parts into four groups, and applying the $(4,3)$-Hyperclique algorithm from \cref{cor:hyperclique}.

\item \emph{Max-3-SAT:}
Max-3-SAT, and more generally Max-Degree-3 CSP, on $n$ variables can be reduced to a polynomial number of instances of $(4,3)$-Hyperclique with $2^{n/4}$ vertices per part~\cite{LincolnWW18,AlmanLPPW26}. \cref{cor:hyperclique} thus solves it in time $\Oh(2^{0.9601 n})$, which recovers the known refutation of the Max-3-SAT Hypothesis~\cite{Fischer26,AlmanLPPW26,ChanIMY26a}.

\item \emph{Arithmetic progressions:}
Deciding whether a set $A\subseteq\fragmentcc{0}{N}$ contains a nontrivial $k$-term arithmetic progression ($k$-AP) reduces to $(k,k-1)$-Hyperclique with $\Oh(N^{2/k})$ vertices per part~\cite[Lemma~5.7]{DudekFGJKMR26}.
\cref{cor:hyperclique} thus solves this problem in time $\tOh(N^{2-2 \alpha_{k-1}/k})$, which recovers the known refutation of the $k$-AP Hypothesis~\cite{Fischer26,AlmanLPPW26,ChanIMY26a}.
For $4$-AP we obtain running time $\Oh(N^{1.9202})$.

\end{itemize}

\subsubsection{Refutation of the Exact Triangle Hypothesis}

Rectangular $3$-wise matrix multiplication recovers the recent refutation of the Exact Triangle Hypothesis~\cite{AlmanW26}, by combining a known reduction from Exact Triangle to Triangle Listing with our algorithm for the latter based on rectangular $3$-wise matrix multiplication.
In more detail, in the Exact Triangle problem we are given an $n$-vertex graph with integer edge weights of absolute value at most $n^{\Oh(1)}$ and the task is to decide whether some triangle has total edge weight 0.
Vassilevska Williams and Xu~\cite[Theorem~3.4]{WilliamsX20} reduced Exact Triangle to Triangle Listing (see also~\cite[Lemma~5.2]{BringmannG25}).
Therefore, \cref{thm:listing} recovers the recent refutation of the Exact Triangle Hypothesis~\cite{AlmanW26}:

\begin{theorem}\label{thm:exact}
Exact Triangle can be solved deterministically in time $\Oh(n^{2.979})$.
\end{theorem}

Since the known reductions~\cite{WilliamsX20,BringmannG25} from Exact Triangle to Triangle Listing are randomized, for completeness we present a deterministic reduction in \cref{sec:consequences}.

Through known reductions (see~\cite{AlmanW26}) \cref{thm:exact} also recovers the recent refutations of the 3SUM, APSP, Min-Plus Convolution, and Weighted $k$-Clique Hypotheses:
\begin{itemize} \setlength\itemsep{0em}

\item 3SUM can be solved in time $\Oh(n^{2 - \eps})$ for some $\eps > 0$,

\item Directed APSP can be solved in time $\Oh(n^{3 - \eps})$ for some $\eps > 0$,

\item Min-Plus Convolution can be solved in time $\Oh(n^{2 - \eps})$ for some $\eps > 0$, and

\item for all $k \ge 3$, Zero-Weight $k$-Clique and Minimum-Weight $k$-Clique can be solved in time $\Oh(n^{(1 - \eps) k})$ for some $\eps > 0$.

\end{itemize}

All of these algorithms are deterministic and assume that input numbers are integers of absolute value $n^{\Oh(1)}$.
The 3SUM, APSP, and Exact Triangle Hypotheses have been refuted even with real input numbers~\cite{AlmanW26,ChanIMY26}. We verify in \cref{app:randomized} that the same follows from our techniques (albeit by randomized algorithms).

\bigskip
Hence, the refutations of both the Hyperclique Hypothesis family~\cite{Fischer26,AlmanLPPW26,ChanIMY26a} and the Exact Triangle Hypothesis family~\cite{AlmanW26} are unified by our new tool, rectangular $k$-wise matrix multiplication.

\subsection{Generalizations}

In our discussion above we focused on Triangle Listing, as the most intensely studied listing problem. In fact, the Triangle Listing algorithm from \cref{thm:listing} generalizes to listing cliques and hypercliques:

\begin{restatable}{theorem}{hypercliquelistingintro}\label{thm:hyperclique-listing-intro}
For all constants $k > h \ge2$, there are constants $\eps_h>0$ and $\eps_{k,h}>0$ such that all $k$-hypercliques in an $h$-uniform $k$-partite hypergraph with $n$ vertices and $m$ hyperedges can be listed deterministically in time $\tOh(n^{(1-\eps_h) k} + t)$ and in time $\tOh(m^{k/h - \eps_{k,h}} + t)$, where $t$ is the number of $k$-hypercliques.
\end{restatable}

Similarly, more results discussed above have natural generalizations to higher $k$ and arity $h$.
Specifically, see \cref{thm:weighted} for algorithms for Exact $k$-Hyperclique in $h$-uniform hypergraphs, Minimum-Weight $k$-Hyperclique in $h$-uniform hypergraphs, and $h$-Wise Min-Plus Product.

\subsection{Organization}

In the main part of this paper we focus on the special case $k=3$, with explicit constants; general $k$ is deferred to the appendix.
\Cref{sec:shy,sec:construction} together prove the case $k=3$ of \cref{thm:rect_k_wise_mm} and \cref{thm:balanced}.
Specifically, \cref{sec:shy} reduces these results to the existence of shy hash functions, and \cref{sec:construction} constructs these hash functions.
\Cref{sec:listing} reduces Triangle Listing to rectangular $3$-wise matrix multiplication and proves \cref{thm:listing}.
\Cref{sec:consequences} derandomizes the reduction from Exact Triangle to Triangle Listing and proves \cref{thm:exact}.
\Cref{app:higher,app:hyperclique-listing,app:weighted} then generalize these results to arbitrary~$k$, without optimizing the constants.
\Cref{app:higher} extends the algorithm of \cref{sec:shy} to rectangular $k$-wise matrix multiplication for every $k$ and completes the proof of \cref{thm:rect_k_wise_mm}.
\Cref{app:hyperclique-listing} uses it to list $k$-hypercliques in $h$-uniform hypergraphs for all $k>h\ge2$, which proves \cref{thm:hyperclique-listing-intro}.
\Cref{app:weighted} derives faster algorithms for weighted hyperclique problems.
Finally, \cref{app:randomized} gives randomized algorithms for Exact Triangle, APSP, and 3SUM on real inputs.

\section{Preliminaries}\label{sec:prelims}

For an integer $n\ge0$, we write $[n]\coloneqq\set{1,\dots,n}$.
For integers $a\le b$, we write $\fragmentcc{a}{b}\coloneqq\set{a,\dots,b}$ and $\fragmentco{a}{b}\coloneqq\set{a,\dots,b-1}$.

\paragraph{Model of computation.}
For matrix products, our algorithms work in two different machine models. The first model is the Word RAM with $\Theta(\log N)$-bit words, where $N$ is the input size. Here we assume all input numbers to be integers fitting into a machine word, and time counts the number of instructions.
The second model is the Real RAM, specifically a Word RAM augmented by special cells that store real numbers, and these special cells can only be accessed by additions, subtractions, and multiplications (as is standard for matrix multiplication~\cite{GallU18,Uznanski26}). Here input numbers can be reals, and time counts the number of instructions including the mentioned operations on real numbers. For matrix products, our algorithms work in both models, while for all other problems we work on the usual Word RAM unless explicitly stated otherwise.

\paragraph{Rectangular matrix multiplication bounds.}
Write $\MM(p,q,r)$ for the time needed to multiply a $p\times q$ matrix by a $q\times r$ matrix.
We use two bounds on rectangular matrix multiplication.

\begin{theorem}[{Coppersmith~\cite{Coppersmith82}; see~\cite[Lemma~C.1]{Williams18}}]\label{fact:copper}
    Two matrices with dimensions $p$, $q$, and $r$, in any order, can be multiplied in time $\tOh(pr)$ if $q \le \min\set{p, r}^{1/6}$.
\end{theorem}

This is a classical result. In~\cite{Coppersmith82} it is actually stated for $q\le\min\set{p,r}^{0.172}$, but for our purposes it is convenient to restrict the exponent to the cleaner number $1/6$.

The next algorithm was recently obtained by Uzna{\'n}ski~\cite{Uznanski26} and by Amanov, van den Berg, and Zuiddam~\cite{AmanovBZ26}, who extended the proof by OpenAI~\cite{OpenAI26a} that the matrix multiplication exponent $\omega$ is at most $9/4$ to rectangular matrix products.

\begin{theorem}[{\cite{Uznanski26,AmanovBZ26}}]\label{fact:rmm}
Let $\alpha\ge \beta\ge \gamma\ge0$ with $\alpha>0$, and put
\[
 \tau=\alpha+\beta\quad\text{if } \gamma\le\frac{\alpha \beta}{\alpha+\beta},
 \qquad\text{and}\qquad
 \tau=\frac{(\alpha \beta+\alpha \gamma+\beta \gamma)^2}{4\alpha \beta \gamma}\quad\text{otherwise}.
\]
Two matrices whose three dimensions are $N^\alpha$, $N^\beta$, and $N^\gamma$, in any order, can be multiplied in time $N^{\tau+o(1)}$.\footnote{Strictly speaking, \cite{Uznanski26,AmanovBZ26} only bound the rank of the corresponding matrix multiplication tensors.
The standard technique of applying a bilinear algorithm for small matrices recursively, combined with a search for better and better such algorithms as $N$ grows, gives a single algorithm with running time $N^{\tau+o(1)}$; see, e.g.,~\cite{Blaser13,CSTheorySE11}.}
\end{theorem}

The two theorems differ in their overhead.
\Cref{fact:copper} loses only a polylogarithmic factor, whereas \cref{fact:rmm} applies to more shapes but loses a factor $N^{o(1)}$.
This is why the bounds with polylogarithmic overhead in \cref{thm:rect_k_wise_mm,thm:listing} are worse than the ones with a subpolynomial overhead.

\paragraph{Hypercliques and partite inputs.}
In an $h$-uniform hypergraph, a \emph{$k$-hyperclique} for $2 \le h \le k$ is a set of $k$ vertices all of whose $h$-element subsets are hyperedges; for $h=2$, these are the $k$-cliques of a graph, and the $3$-cliques are the triangles.
Some of our results on $k$-hypercliques are stated for general $n$-vertex hypergraphs, but in their proofs we may assume that the hypergraph is \emph{$k$-partite}: its vertex set is partitioned into parts $V_1,\dots,V_k$ of size $n$ each, and every hyperedge has at most one vertex in each part.
Indeed, let $V_1,\dots,V_k$ be $k$ copies of the vertex set $\fragmentco{0}{n}$, and for every hyperedge $\set{u_1,\dots,u_h}$ with $u_1<\dots<u_h$ and all $1\le i_1<\dots<i_h\le k$, add a hyperedge on the copies of $u_1,\dots,u_h$ in $V_{i_1},\dots,V_{i_h}$, respectively.
Then every $k$-hyperclique $\set{u_1,\dots,u_k}$ with $u_1<\dots<u_k$ corresponds to exactly one $k$-hyperclique of the new hypergraph, formed by the copies of $u_1,\dots,u_k$ in $V_1,\dots,V_k$, and every $k$-hyperclique of the new hypergraph arises in this way.
For every constant $k$, the numbers of vertices and hyperedges in such a construction grow only by a constant factor.

\section{Rectangular \texorpdfstring{$3$}{3}-wise matrix product via shy hash functions}\label{sec:shy}

In this section we present an algorithm for rectangular $3$-wise matrix product that proves the case $k=3$ of \cref{thm:rect_k_wise_mm} and \cref{thm:balanced}.
Shy hash functions are the key ingredient of this algorithm.
We first define them and state the bounds that we use, deferring their construction to \cref{sec:construction}.
After that, we explain how the algorithm uses them.

\paragraph{Shy hash functions.}\label{sec:partitions}
A hash function $h\colon[B]\times[n]\to[C]$ maps pairs $(b,j)$ of a \emph{row} $b$ and a \emph{column}~$j$ to $C$ \emph{buckets}, where the bucket $c\in[C]$ consists of the pairs in $h^{-1}(c)$.

\begin{definition}[Shy hash function]\label{def:shy}
Let $B,n,C \ge 1$ be integers, and let $s \ge 0$.
A hash function $h\colon[B]\times[n]\to[C]$ is called \emph{$s$-shy} if every column $j\in[n]$ has a set $\mathcal B_j\subseteq[B]$ of at most $s$ rows with the following property: if $(b,j)$ and $(b',j')$ are distinct pairs with $h(b,j)=h(b',j')$, then $b'\in\mathcal B_j$.
\end{definition}

Our algorithm needs shy hash functions with few buckets and small~$s$.
The following theorem provides the ones that we use.

\begin{theorem}\label{thm:shy}
Let $B$ and $n$ be positive integers.
\begin{enumerate}[label=(\alph*)]
\item\label{it:shy-a} If $B\in\Theta(n^{1/3})$, there is an $\Oh(B^{11/20})$-shy hash function $h\colon[B]\times[n]\to[C]$ with $C\in\Oh(B^{34/9})$ whose buckets have size at most $R\in\Oh(B^{2/9})$.
\item\label{it:shy-b} If $B\in\Theta(n^{15/256})$, there is an $\Oh(B^{3/20})$-shy hash function $h\colon[B]\times[n]\to[C]$ with $C\in\Oh(B^{18})$ whose buckets have size at most $R\in\Oh(B^{1/15})$.
\item\label{it:shy-c} If $B\in\Theta(n^{2/3})$, there is an $\Oh(B^{3/4})$-shy hash function $h\colon[B]\times[n]\to[C]$ with $C\in\Oh(B^{9/4})$ whose buckets have size at most $R\in\Oh(B^{1/4})$.
\end{enumerate}
In all three cases, the buckets of $h$ and the sets $\mathcal B_j$ can be computed deterministically in time $\tO(BnR)$.
\end{theorem}

\paragraph{The main algorithm.}
Consider a $3$-wise matrix product of shape $(n,n,n,m)$, as defined in \cref{sec:intro}.
That is, let $V_1,V_2,V_3$ be sets of size $n$, let $V_4$ be a set of size $m$, and let
\[
 X\in\mathbb R^{V_1\times V_2\times V_4},\qquad
 Y\in\mathbb R^{V_1\times V_3\times V_4},\qquad
 Z\in\mathbb R^{V_2\times V_3\times V_4}.
\]
Our goal is to compute, for all $(i,j,k)\in V_1\times V_2\times V_3$,
\begin{equation}\label{eq:target}
 T[i,j,k] \coloneqq \sum_{\ell\in V_4}X[i,j,\ell]\cdot Y[i,k,\ell]\cdot Z[j,k,\ell].
\end{equation}
In particular, if $X$, $Y$, and $Z$ are the indicator tensors of the hyperedges of a $3$-uniform hypergraph with parts $V_1,\dots,V_4$, then for every hyperedge $\{i,j,k\}$, the entry $T[i,j,k]$ is the number of $4$-hypercliques that contain it.

Write $n=AB$ for integers $A$ and $B$, and identify $V_1$ with $[A]\times[B]$.
An index $i=(a,b)\in V_1$ thus consists of a \emph{block} $a$ and a row $b$.
Fix an $s$-shy hash function $h\colon[B]\times[n]\to[C]$ whose buckets have size at most $R$.
The same hash function is used for every block $a$.
Identify $V_2$ with the set $[n]$ of columns of $h$.

For $a\in[A]$, a bucket $c\in[C]$, $k\in V_3$, and $\ell\in V_4$, define
\[
 U[a,c,k,\ell]\coloneqq\sum_{(b',j')\colon h(b',j')=c}X[(a,b'),j',\ell]\cdot Y[(a,b'),k,\ell].
\]
For fixed $a$ and $\ell$, compute $U$ as the product of matrices
\[
 X^{a,\ell}[c,b'] \coloneqq \sum_{j'\colon h(b',j')=c}X[(a,b'),j',\ell]
 \qquad\text{and}\qquad
 Y^{a, \ell}[b', k] \coloneqq Y[(a,b'),k,\ell].
\]
Entry $(c,k)$ of the product is $U[a,c,k,\ell]$.
This takes $Am$ products of shape $C\times B\times n$.

For a target $((a,b),j,k)$, define
\begin{align*}
 S[(a,b),j,k]&\coloneqq\sum_{\ell\in V_4} U[a,h(b,j),k,\ell]\cdot Z[j,k,\ell]\\
 &=\sum_{b'\in[B]}\ \sum_{\ell\in V_4}
  \Biggl(\ \sum_{j'\colon h(b',j')=h(b,j)}X[(a,b'),j',\ell]\Biggr)\cdot
  Y[(a,b'),k,\ell]\cdot Z[j,k,\ell],
\end{align*}
which for every fixed $c$ and $k$ can be computed as the product of matrices
\[
 U^{c,k}[a,\ell]\coloneqq U[a,c,k,\ell]
 \qquad\text{and}\qquad
 Z^{c,k}[\ell,(b,j)]\coloneqq Z[j,k,\ell]
\]
for $(b,j)\in h^{-1}(c)$. Entry $(a, (b, j))$ of the product is $S[(a,b),j,k]$.
This takes $Cn$ products of shape $A\times m\times R$.

It remains to subtract the \emph{correction}
\[
 E[(a,b),j,k]\coloneqq\sum_{b'\in\mathcal B_j}\ \sum_{\ell\in V_4}
  \Biggl(\ \sum_{\substack{j'\colon h(b',j')=h(b,j)\\ (b',j')\ne(b,j)}}X[(a,b'),j',\ell]\Biggr)\cdot
  Y[(a,b'),k,\ell]\cdot Z[j,k,\ell]
\]
from each entry to obtain $T[(a,b),j,k]=S[(a,b),j,k]-E[(a,b),j,k]$.
To compute $E$, fix $a$ and $j$ and compute the product of the matrices
\[
 L^{a,j}[b,(b',\ell)]\coloneqq\sum_{\substack{j'\colon h(b',j')=h(b,j)\\(b',j')\ne(b,j)}}X[(a,b'),j',\ell]\qquad\text{and}\qquad
 P^{a,j}[(b',\ell),k]\coloneqq Y[(a,b'),k,\ell]\cdot Z[j,k,\ell]
\]
for $b' \in \mathcal B_j$. Entry $(b,k)$ of the product is $E[(a,b),j,k]$.
This takes $An$ products of shape $B\times sm\times n$.

\medskip

The above simple algorithm has two features that make it efficient.
The sum $U$ is computed once per bucket and is reused by all members of the bucket.
In the correction, for a fixed target column $j$, the other members of the buckets of the pairs $(b,j)$ occupy at most $s$ rows.
We obtain the following theorem.

\begin{theorem}\label{thm:cost}
Let $B\le n$ and $A\coloneqq\lceil n/B\rceil$, and suppose that an $s$-shy hash function $h\colon[B]\times[n]\to[C]$ whose buckets have size at most $R$ is given as a list of its buckets together with the sets $\mathcal B_j$.
Then all values $T[i,j,k]$ can be computed in time
\begin{equation}\label{eq:cost}
 \Oh\bigl(Am\cdot\MM(C,B,n)+Cn\cdot\MM(A,m,R)+An\cdot\MM(B,sm,n)+n^2mR\bigr).
\end{equation}
\end{theorem}

\begin{proof}
The entries of all matrices $X^{a,\ell}$ are filled in time $\Oh(ABnm)=\Oh(n^2m)$, since every entry $X[(a,b'),j',\ell]$ contributes to exactly one sum.
For the matrices $L^{a,j}$, every entry $X[(a,b'),j',\ell]$ contributes to at most $R-1$ other members of the bucket of $(b',j')$, for a total time of $\Oh(ABnmR)=\Oh(n^2mR)$.
All other matrices are constructed in time linear in their size.
The bound follows.
\end{proof}

\paragraph{The main theorems.} We are now ready to prove the bounds of \cref{thm:rect_k_wise_mm} for $k=3$.

\begin{proof}[Proof of \cref{thm:rect_k_wise_mm} for $k=3$]
We first explain when the bound of \cref{thm:cost} is $n^{3+o(1)}$.
Since $AB<2n$, the outputs of the three batches have total sizes
\[
 Am\cdot Cn<\frac{2n^2mC}{B},\qquad Cn\cdot AR<\frac{2n^2CR}{B},\qquad An\cdot Bn<2n^3 .
\]
Hence~\eqref{eq:cost} is $n^{3+o(1)}$ if the following two conditions hold.
\begin{enumerate}[label=(\roman*)]
\item $mC$ and $CR$ are in $\Oh(Bn)$, and $mR\in\Oh(n)$.
Then the first two batches have output size $\Oh(n^3)$, and $n^2mR\in\Oh(n^3)$.
\item Every product takes time $n^{o(1)}$ times its output size.
\end{enumerate}
To achieve (ii), we need the inner dimensions of the three matrix products to be significantly smaller than the outer ones.
Similar but stricter conditions are required to achieve time $\tOh(n^3)$.
We start with the shape $(n,n,n,n^{1/15})$.

\paragraph{Shape \texorpdfstring{$(n,n,n,n^{1/15})$}{(n,n,n,n\textasciicircum{}(1/15))}.}
Let $m\le n^{1/15}$ and $B\coloneqq\lceil n^{1/3}\rceil$, so that $n\in\Theta(B^3)$ and $A=\lceil n/B\rceil\in\Theta(B^2)$.
Apply \cref{thm:cost} with the hash function $h\colon[B]\times[n]\to[C]$ of \cref{thm:shy}\ref{it:shy-a}.
Thus $C\in\Oh(B^{34/9})$, $R\in\Oh(B^{2/9})$, and $s\in\Oh(B^{11/20})$.
Condition~(i) from above holds, since $m \le n^{1/15} \le B^{1/5}$, so that $mC\in\Oh(B^{1/5+34/9})$ and $CR\in\Oh(B^4)$ are in $\Oh(Bn)$, and $mR\in\Oh(B^{1/5+2/9})\subseteq\Oh(n)$.
For condition~(ii), we consider the three batches of matrix products and check the bound $\gamma\le \alpha \beta/(\alpha+\beta)$ of \cref{fact:rmm}.
\begin{itemize}
\item The first batch has outer sides $C\in\Oh(B^{34/9})$ and $n\in\Theta(B^3)$ and inner side $B$, and
\[
 1\le\frac{(34/9)\cdot3}{34/9+3}=\frac{102}{61}.
\]
\item The second batch has outer sides $A\in\Theta(B^2)$ and $R\in\Oh(B^{2/9})$ and inner side $m\le B^{1/5}$, and
\[
 \frac15\le\frac{2\cdot(2/9)}{2+2/9}=\frac15.
\]
\item The third batch has outer sides $B$ and $n\in\Theta(B^3)$ and inner side $sm\in\Oh(B^{3/4})$, and
\[
 \frac34\le\frac{1\cdot3}{1+3}=\frac34.
\]
\end{itemize}
Hence, by \cref{fact:rmm}, every product takes time $n^{o(1)}$ times its output size, and \cref{thm:cost} gives the bound $n^{3+o(1)}$.
Constructing the hash function takes time $\tO(BnR)=\tO(n^{38/27})$.

\paragraph{Shape \texorpdfstring{$(n,n,n,n^{1/1536})$}{(n,n,n,n\textasciicircum{}(1/1536))}.}
Here we use part~\ref{it:shy-b} of \cref{thm:shy} instead, and obtain the bound with polylogarithmic overhead.
Let $m\le n^{1/1536}$ and $B\coloneqq\lceil n^{15/256}\rceil$, so that $n\in\Theta(B^{17+1/15})$ and $A=\lceil n/B\rceil\in\Theta(B^{16+1/15})$.
Moreover, $m\le n^{1/1536}\le B^{1/90}$.
Use the hash function $h\colon[B]\times[n]\to[C]$ of \cref{thm:shy}\ref{it:shy-b}, so $C\in\Oh(B^{18})$, $R\in\Oh(B^{1/15})$, and $s\in\Oh(B^{3/20})$.
Condition~(i) from above holds, since $mC\in\Oh(B^{18+1/90})$ and $CR\in\Oh(B^{18+1/15})$ are in $\Oh(Bn)$, and $mR\in\Oh(B^{1/15+1/90})\subseteq\Oh(n)$.
For condition~(ii), we again consider the three batches of matrix products and check the bound $q\le\min\set{p,r}^{1/6}$ of \cref{fact:copper}.
\begin{itemize}
\item The first batch has smaller outer side $n$ and inner side $B\in\Oh(n^{1/6})$.
\item The second batch has smaller outer side $R$ and inner side $m\le B^{1/90}\in\Oh(R^{1/6})$.
\item The third batch has smaller outer side $B$ and inner side $sm\in\Oh(B^{3/20+1/90})\subseteq\Oh(B^{1/6})$.
\end{itemize}
By \cref{fact:copper}, every product takes time $\polylog n$ times its output size, so \cref{thm:cost} gives the bound $\tO(n^3)$.
Constructing the hash function takes time $\tO(BnR) \subseteq \tO(n^{17/16})$.
\end{proof}

Finally, part~\ref{it:shy-c} of \cref{thm:shy} gives \cref{thm:balanced}.
Here we apply \cref{thm:cost} with $m=n$.

\begin{proof}[Proof of \cref{thm:balanced}]
Consider a $3$-wise matrix product of shape $(n,n,n,n)$.
Let $B\coloneqq\lceil n^{2/3}\rceil$, so that $A=\lceil n/B\rceil\in\Theta(n^{1/3})$.
Apply \cref{thm:cost} with $m=n$ and the hash function $h\colon[B]\times[n]\to[C]$ of \cref{thm:shy}\ref{it:shy-c}.
Thus $C\in\Oh(n^{3/2})$, $R\in\Oh(n^{1/6})$, and $s\in\Oh(n^{1/2})$.
We bound the time of the three batches of matrix products by \cref{fact:rmm}, using the exponents of their sides in powers of~$n$.
\begin{itemize}
\item The first batch consists of $Am\in\Theta(n^{4/3})$ products with outer sides $C\in\Oh(n^{3/2})$ and $n$ and inner side $B\in\Theta(n^{2/3})$.
Each of them takes time $n^{\tau+o(1)}$ with
\[
 \tau=\frac{\bigl(\frac32\cdot1+\frac32\cdot\frac23+1\cdot\frac23\bigr)^2}{4\cdot\frac32\cdot1\cdot\frac23}=\frac{361}{144},
\]
so the batch takes time $n^{4/3+361/144+o(1)}=n^{553/144+o(1)}$.
\item The second batch consists of $Cn\in\Oh(n^{5/2})$ products with outer sides $A\in\Theta(n^{1/3})$ and $R\in\Oh(n^{1/6})$ and inner side $m=n$.
Each of them takes time $n^{1+1/3+o(1)}$, so the batch takes time $n^{5/2+4/3+o(1)}=n^{552/144+o(1)}$.
\item The third batch consists of $An\in\Theta(n^{4/3})$ products with outer sides $B\in\Theta(n^{2/3})$ and $n$ and inner side $sm\in\Oh(n^{3/2})$.
Their sides have the same exponents as in the first batch, so the batch takes time $n^{553/144+o(1)}$ as well.
\end{itemize}
The remaining term of~\eqref{eq:cost} is $n^2mR\in\Oh(n^{19/6})$.
Thus \cref{thm:cost} computes all values $T[i,j,k]$ in time $n^{553/144+o(1)} \subseteq \Oh(n^{3.8403})$.
Constructing the hash function takes time $\tO(BnR)=\tO(n^{11/6})$.
\end{proof}

\section{Constructing shy hash functions}\label{sec:construction}

A shy hash function must reconcile two demands.
Its number $C$ of buckets must be small, yet for every column $j$, the other members of the buckets of the $B$ pairs $(b,j)$ may occupy only $s\ll B$ rows.

All our constructions have the following form.
A bucket is associated with a bit string $z\in\bits^v$, and its members are the \emph{views} of $z$ through $R$ \emph{windows} $A_1,\dots,A_R\subseteq[v]$ of size $d$ each.
The view through $A$ has the row $z|_A\in\bits^d$ and the column $(A,z|_{[v]\setminus A})$, where $z|_Q\in\bits^{|Q|}$ is the restriction of $z$ to the positions in $Q$.
Fixing the column of a view fixes all bits of $z$ outside its window $A$.
The view through some other window $A'$ has a row that is determined up to the bits of $z$ in $A \cap A'$, so there are $2^{|A \cap A'|}$ such rows.
Summing over all $A' \neq A$, we get that the shyness parameter $s$ of the hash function is bounded by $\max_A \sum_{A'\ne A}2^{|A\cap A'|}$.

This resembles a variation of combinatorial designs~\cite{ColbournD07}.
However, while combinatorial designs bound the maximum intersection size, we aim to bound the exponential sum $\sum_{A'\ne A}2^{|A\cap A'|}$.
A similar concept is known as \emph{weak designs}~\cite{RazRV02}.
The difference is that in weak designs we only consider the sum over $A'$ that stand before $A$ in the order $A_1,\dots,A_R$.
Nevertheless, the proofs below are heavily inspired by the construction of weak designs by Raz, Reingold, and Vadhan~\cite{RazRV02}.
Restrictions of a bit string to a family of windows are also the basis of the pseudorandom generator of Nisan and Wigderson~\cite{NisanW94}.

\paragraph{From windows to shy hash functions.}
For a family $\Fam$ of subsets of $[v]$, we define
\[
 s(\Fam)\coloneqq\max_{A\in\Fam}\ \sum_{A'\in\Fam\setminus\{A\}}2^{|A\cap A'|}.
\]
We formalize the above discussion in the following lemma.

\begin{lemma}\label{lem:windows}
Let $d\le v$, and let $\Fam$ be a family of $R$ distinct $d$-element subsets of $[v]$.
Then there is an $s(\Fam)$-shy hash function $h\colon[B]\times[n]\to[C]$ whose buckets have size $R$, where $B=2^d$, $n=R\cdot2^{v-d}$, and $C=2^v$.
Given $\Fam$, the buckets of $h$ and the corresponding sets $\mathcal B_j$ can be computed in time $\tO(BnR)$.
\end{lemma}

\begin{proof}
The rows are the strings $b\in\bits^d$.
The columns are the pairs $(A,y)$ with $A\in\Fam$ and $y\in\bits^{[v]\setminus A}$, so there are $R\cdot2^{v-d}=n$ of them.
The buckets are the strings $z\in\bits^v$.
A pair $(b,(A,y))$ determines the string $z\in\bits^v$ with $z|_A=b$ and $z|_{[v]\setminus A}=y$, and we set $h(b,(A,y))\coloneqq z$.
For every $z$ and every $A\in\Fam$, exactly one pair in the bucket of $z$ has a column with window $A$, namely $(z|_A,(A,z|_{[v]\setminus A}))$.
Hence there are $C=2^v$ buckets of exactly $R$ pairs each.

Fix a column $j=(A,y)$, and let $h(b,j)=z$, so that $z|_{[v]\setminus A}=y$.
Every other pair in the bucket of $z$ is $(z|_{A'},(A',z|_{[v]\setminus A'}))$ for some $A'\in\Fam\setminus\{A\}$.
Its row $z|_{A'}$ is determined by $A'$, by $y$, and by the bits $z|_{A\cap A'}$, so it takes $2^{|A\cap A'|}$ values as $b$ ranges over all rows.
Let $\mathcal B_j$ be the set of all these rows.
Then $|\mathcal B_j|\le\sum_{A'\ne A}2^{|A\cap A'|}\le s(\Fam)$, as required.

To compute $h$, enumerate all $z$ and $A$ to list the buckets.
Then, for each of the $Bn$ pairs, record its column together with the rows of its $R-1$ partners.
Sort and remove duplicates to obtain the sets $\mathcal B_j$.
This takes time $\tO(BnR)$.
\end{proof}

\paragraph{Controlling the size of \texorpdfstring{$\Fam$}{A}.}
As we show later, it is easy to find a structured family $\Cand$ of subsets of $[v]$ with a small value of $s(\Cand) / |\Cand|$.
However, the size of such a family may be too large for our purposes.
The following lemma shows how to choose a subfamily $\Fam$ of $\Cand$ of prescribed size $R$ with approximately the same value of $s(\Fam)/ |\Fam|$.
We choose windows from $\Cand$ greedily, minimizing the exponential mean weight against the already chosen ones.
As the bound on $s(\Fam)$ requires windows to have small exponential mean weight against \emph{all} other selected windows, we collect twice as many windows first and then filter out the expensive ones.

\begin{lemma}\label{lem:select}
    Let $\Cand$ be a family of $d$-element subsets of $[v]$ such that \[\mathbb E_{A' \in \Cand}\,2^{|A\cap A'|}\le W\] for every $A\in\Cand$.
Given some integer $R$ with $2RW<2^d$, one can deterministically select $R$ distinct members of $\Cand$ that form a family $\Fam$ with $s(\Fam)\le4RW$, in time $\Oh(|\Cand|R^2v)$.
\end{lemma}

\begin{proof}
Call $2^{|A \cap A'|}$ the \emph{weight} of $A$ against $A'$.
We first build a list $\mathcal{L}\subseteq\Cand$ of $2R$ sets, starting from the empty list.
Suppose that the list currently has $t<2R$ sets.
Append a candidate $A\in\Cand\setminus\mathcal{L}$ that minimizes the total weight
\[\sum_{A' \in \mathcal{L}} 2^{|A\cap A'|}\]
against the listed sets.
By the lemma statement, a uniformly random $A \in \Cand$ has expected weight at most $W$ against every $A' \in \mathcal{L}$, so by linearity of expectation some $A\in\Cand$ has total weight at most $tW<2^d$.
Every listed set has weight $2^d$ against itself, so this $A$ is not on the list, and the appended candidate has total weight at most $tW$.

Hence the total weight of all unordered pairs in $\mathcal{L}$ is bounded by
\[\sum_{t=0}^{2R-1} tW = \binom{2R}{2}W.\]
For $A\in\mathcal{L}$, let
\[w(A)\coloneqq\sum_{A'\in\mathcal{L}\setminus\{A\}}2^{|A\cap A'|}\]
be the weight of $A$ against all other listed sets.
Every unordered pair contributes to two of these sums, so the average of $w(A)$ over $A \in \mathcal{L}$ is at most $2\binom{2R}{2}W/(2R)=(2R-1)W$.
Keep the $R$ sets $A\in\mathcal{L}$ for which $w(A)$ is smallest.
By Markov's inequality, each of them has $w(A)\le2(2R-1)W<4RW$, and removing the other sets only decreases the weights.
This finishes the construction.

Each of the $2R$ steps scans all candidates against at most $2R$ listed sets, which gives the desired time complexity.
\end{proof}

\paragraph{Windows with a fixed number of positions per block.}
As the base construction, we split the $v$ coordinates into blocks and let every window take the same number of positions from each block.
Then overlaps in different blocks are independent.
We let $\Cand$ contain all such windows and then use \cref{lem:select} to reduce the size to~$R$, and \cref{lem:windows} to obtain a shy hash function.

\begin{lemma}[{cf.~\cite[Lemma~15]{RazRV02}}]\label{lem:blocks}
Let $\sigma\ge\kappa\ge1$ and $p\ge1$ be integers.
Let $w\coloneqq\mathbb E\,2^{|A\cap A'|}$, where~$A$ is a fixed $\kappa$-element subset of $[\sigma]$ and $A'$ is a uniformly random $\kappa$-element subset of $[\sigma]$.
If $R$ is an integer with $2Rw^p<2^{\kappa p}$, then there is a $4Rw^p$-shy hash function $h\colon[B]\times[n]\to[C]$ whose buckets have size $R$, where
\[
 B=2^{\kappa p},\qquad n=R\cdot2^{(\sigma-\kappa)p},\qquad C=2^{\sigma p}.
\]
The buckets of $h$ and the sets $\mathcal B_j$ can be computed in time $\tO\bigl(\binom{\sigma}{\kappa}^pR^2+BnR\bigr)$.
\end{lemma}

\begin{proof}
Let $v=\sigma p$ and $d=\kappa p$, and split $[v]$ into $p$ blocks of $\sigma$ consecutive positions.
Let $\Cand$ consist of all sets with exactly $\kappa$ positions in each block.
For a fixed $A\in\Cand$ and a uniformly random~$A'\in\Cand$, we have $\mathbb E\,2^{|A\cap A'|}=w^p$ by the definition of $w$.
\Cref{lem:select} with $W=w^p$ selects a family~$\Fam$ of~$R$ windows with $s(\Fam) \le 4Rw^p$ in time $\Oh(\binom{\sigma}{\kappa}^pR^2v)$, and \cref{lem:windows} turns $\Fam$ into a hash function in time~$\tOh(BnR)$.
\end{proof}

\paragraph{Plugging in the numbers.}
We are now ready to prove \cref{thm:shy}.
The parameters below are chosen to keep the calculations simple, not to obtain the very best possible constants.

\begin{proof}[Proof of \cref{thm:shy}]
In all three cases, we apply \cref{lem:blocks} with suitable parameters.
This yields an $s$-shy hash function $\hat h\colon[\hat B]\times[\hat n]\to[C]$ whose buckets have size $R$, together with sets $\hat{\mathcal B}_j$, where $B \le \hat B\in \Oh(B)$ and $n \le \hat n\in \Oh(n)$.
Then the restriction $h$ of $\hat h$ to $[B]\times[n]$ is $s$-shy with the sets $\mathcal B_j\coloneqq\hat{\mathcal B}_j\cap[B]$, and its buckets have size at most $R$.

\paragraph{Part~\ref{it:shy-a}.}
Let $d=9p$ be the smallest positive multiple of $9$ with $\hat B\coloneqq2^d\ge B$ and $\hat B^3\ge n$.
Apply \cref{lem:blocks} with $\sigma=34$, $\kappa=9$, and $R=4^p$.
A uniformly random $9$-subset of a block of size $34$ shares exactly $i$ positions with a fixed $9$-subset with probability $\binom9i\binom{25}{9-i}/\binom{34}9$, so
\[
 w=\binom{34}{9}^{-1}\sum_{i=0}^{9}\binom9i\binom{25}{9-i}2^i=\frac{381663517}{52451256}<\frac{15}{2}.
\]
Thus $Rw^p<30^p$, and in particular $2Rw^p<2\cdot30^p<2^{9p}$.
Therefore, \cref{lem:blocks} is applicable.
Since~$30^{20}<2^{99}$, the shyness parameter is bounded by $4Rw^p<4\cdot30^p\le4\cdot2^{99p/20}\in\Oh(B^{11/20})$.
The remaining parameters are $\hat n=4^p\cdot2^{25p}=\hat B^3\ge n$, $C=2^{34p}\in\Oh(B^{34/9})$, and $R=\hat B^{2/9}\in\Oh(B^{2/9})$.
Since $\binom{34}{9}<2^{26}$, the construction time is $\tO(2^{30p}+\hat B\hat n R)=\tO(BnR)$.

\paragraph{Part~\ref{it:shy-b}.}
Let $d$ be the smallest positive multiple of $15$ with $\hat B\coloneqq2^d\ge B$ and $\hat B^{17+1/15}\ge n$.
Apply \cref{lem:blocks} with $\sigma=18$, $\kappa=1$, $p=d$, and $R=2^{d/15}$.
A uniformly random position in a block of size $18$ coincides with a fixed position with probability $1/18$, so
\[
 w=\frac{17}{18}+\frac{2}{18}=\frac{19}{18}.
\]
Since $(1+1/18)^{18}<e<2^{3/2}$, we have $w^p<2^{d/12}$.
Thus the shyness parameter is bounded by $4Rw^p<2^{2+d/15+d/12}\in\Oh(B^{3/20})$.
In particular, \cref{lem:blocks} is applicable because $2Rw^p<2^{1+3d/20}<2^d$.
The remaining parameters are $\hat n=R\cdot2^{17d}=\hat B^{17+1/15}\ge n$, $C=2^{18d}\in\Oh(B^{18})$, and $R=\hat B^{1/15}\in\Oh(B^{1/15})$.
Since $18^p<2^{5d}=\hat B^5$, the construction time is $\tO(\hat B^5R^2+\hat B\hat n R)=\tO(BnR)$.

\paragraph{Part~\ref{it:shy-c}.}
Let $d=4p$ be the smallest positive multiple of $4$ with $\hat B\coloneqq2^d\ge B$ and $\hat B^{3/2}\ge n$.
Apply \cref{lem:blocks} with $\sigma=9$, $\kappa=4$, and $R=2^p$.
A uniformly random $4$-subset of a block of size $9$ shares exactly $i$ positions with a fixed $4$-subset with probability $\binom4i\binom5{4-i}/\binom94$, so
\[
 w=\binom94^{-1}\sum_{i=0}^4\binom4i\binom5{4-i}2^i=\frac{5+80+240+160+16}{126}=\frac{167}{42}<4 .
\]
Thus $Rw^p<8^p = \hat B^{3/4}$, and in particular $2Rw^p<2\cdot8^p\le2^{4p}$.
Therefore, \cref{lem:blocks} is applicable, and the shyness parameter is bounded by $4Rw^p\in\Oh(B^{3/4})$.
The remaining parameters are $\hat n=2^p\cdot2^{5p}=\hat B^{3/2}\ge n$, $C=2^{9p}\in\Oh(B^{9/4})$, and $R=\hat B^{1/4}\in\Oh(B^{1/4})$.
Since $\binom94<2^7$, the construction time is $\tO(2^{9p}+\hat B\hat n R)=\tO(BnR)$.
\end{proof}

\section{Triangle Listing via rectangular \texorpdfstring{$3$}{3}-wise matrix product}\label{sec:listing}

In this section we reduce Triangle Listing to a Boolean version of rectangular $3$-wise matrix product.

\paragraph{Boolean \texorpdfstring{$k$}{k}-wise matrix product.}
The \emph{Boolean $k$-wise matrix product} is the Boolean analogue of the $k$-wise matrix product from \cref{sec:intro}.
It takes as input tensors $X^q\in\set{0,1}^{n_1\times\dots\times n_{q-1}\times n_{q+1}\times\dots \times n_{k+1}}$ for $q=1,\dots,k$ and computes $T\in\set{0,1}^{n_1\times\dots\times n_k}$ defined by
\[
 T[i_1,\dots,i_k]=\bigvee_{\ell\in[n_{k+1}]}\ \bigwedge_{q=1}^{k}X^q[i_1,\dots,i_{q-1},i_{q+1},\dots,i_k,\ell].
\]
For $k=2$, this is the Boolean product of two matrices.
The Boolean version trivially reduces to the integer version.

\paragraph{The reduction.}
We now prove the following theorem that reduces Triangle Listing to rectangular Boolean $3$-wise matrix product.

\begin{theorem}\label{thm:reduction}
    Let $\delta \in (0, 1]$, and let $f \colon \Z_{>0} \to \Z_{>0}$ be nondecreasing.
Suppose that for every $s$, the Boolean $3$-wise matrix product of shape $(s,s,s,\lfloor s^\delta\rfloor)$ can be computed (deterministically) in time $\Oh(s^3f(s))$.
Then all $t$ triangles of an $n$-vertex graph can be listed (deterministically) in time
\[
 \tO\Bigl(\bigl(n^{9/(3+\delta)}+t\bigr)\cdot f(\Oh(n))\Bigr).
\]
\end{theorem}

\noindent The remainder of this section is devoted to the proof of this theorem.
Fix the constant $\delta \in (0, 1]$ and the function $f$ from the theorem statement throughout the section.

\paragraph{Boxes and refinement.}
As explained in \cref{sec:prelims}, we may assume that the graph is $3$-partite with parts $V_1,V_2,V_3$ of size $n$ each.
Without loss of generality, $n$ is a power of two.
Identify each part $V_1,V_2,V_3$ with $\fragmentco{0}{n}$.

For a power of two $L\le n$, called a \emph{level}, a \emph{box} at level $L$ is a triple $c=(c_1,c_2,c_3)\in\fragmentco{0}{L}^3$.
It consists of the vertex triples $(n/L)\cdot c+r$ with $r\in\fragmentco{0}{n/L}^3$, where vector addition and multiplication by a scalar are taken coordinatewise.
A box is \emph{occupied} if it contains a triangle.
A box $c$ at level $L$ has eight \emph{children} at level $2L$, which together consist of the same vertex triples as $c$.
At each level, at most $t$ boxes are occupied.
At level $n$, each box is a vertex triple, and the occupied boxes are exactly the triangles.

The algorithm determines the occupied boxes level by level, starting from a coarse level $s$ and ending at level $n$.
The same refinement is used by Vassilevska Williams and Williams~\cite{WilliamsW18}, who test the eight children of a box separately; we instead test many boxes with a single matrix product.
At level $s$, all $s^3$ boxes are candidates.
At every later level, the candidates are the children of the occupied boxes of the previous level, so there are at most $8t$ of them.
It remains to decide which candidates are occupied, via a reduction to rectangular Boolean $3$-wise matrix product.

\paragraph{Testing many boxes with one query.}
Fix a level $L$ and a power of two $b\le L$.
We hash all $L^3$ boxes at level $L$ into a $b \times b \times b$ grid.
Write each coordinate of a box as $c_i=q_i b+v_i$ with $0\le v_i<b$.
This splits the boxes into $(L/b)^3$ \emph{blocks} $q=(q_1,q_2,q_3)$ of $b^3$ boxes each, and $v=(v_1,v_2,v_3)$ is the position of the box inside its block.
Every block $q$ receives a \emph{shift} $z(q)\in\fragmentco{0}{b}^3$, and a box $c=qb+v$ in block $q$ is mapped to the \emph{image}
\[
 h(c)\coloneqq v\oplus z(q)\in\fragmentco{0}{b}^3,
\]
where $\oplus$ is the bitwise exclusive-or, taken coordinatewise.
Distinct boxes of the same block have distinct images.
Thus every image receives exactly one box from each block.

\begin{lemma}\label{lem:test}
Suppose that $(n/b)^3\le b^\delta$.
Given $z$, one can decide for every image $y\in\fragmentco{0}{b}^3$ whether some occupied box has image $y$ in total time $\Oh(b^3f(b))$.
\end{lemma}

\begin{proof}
We build an instance of Boolean $3$-wise matrix product whose outer index sets are three copies of $\fragmentco{0}{b}$, and whose inner index set $W$ consists of the pairs $w=(q,r)$ of a block $q$ and an offset $r\in\fragmentco{0}{n/L}^3$.
For $y_i\in\fragmentco{0}{b}$ and $w=(q,r)$, let
\[
 g_i(y_i,w)\coloneqq\bigl(q_i b+(y_i\oplus z_i(q))\bigr)\cdot\frac nL+r_i\ \in V_i .
\]
Thus the triple $(g_1(y_1,w),g_2(y_2,w),g_3(y_3,w))$ is $(n/L)\cdot c+r$ for the box $c$ of block $q$ with image~$y$.
Let $X[y_1,y_2,w]$ be $1$ if $g_1(y_1,w)$ and $g_2(y_2,w)$ are adjacent, and $0$ otherwise.
Define $Y[y_1,y_3,w]$ and $Z[y_2,y_3,w]$ in the same way for the pairs $g_1(y_1,w),g_3(y_3,w)$ and $g_2(y_2,w),g_3(y_3,w)$.
This is well defined, since $g_i(y_i,w)$ depends only on $y_i$ and $w$.

Now $X[y_1,y_2,w]=Y[y_1,y_3,w]=Z[y_2,y_3,w]=1$ if and only if the three vertices $g_i(y_i,w)$ form a triangle.
This triangle lies in the box of block $q$ with image $y$.
Conversely, a triangle $(u_1,u_2,u_3)$ in a box of block $q$ with image $y$ arises in this way from $w=(q,r)$ with $r_i=u_i\bmod(n/L)$.
Hence the entry $T[y_1,y_2,y_3]$ of the Boolean product is $1$ if and only if some occupied box has image $y$.

The inner index set has $|W|=(L/b)^3(n/L)^3=(n/b)^3\le b^\delta$ elements by the assumption of the lemma, so a single Boolean $3$-wise matrix product of shape $(b,b,b,\lfloor b^\delta\rfloor)$ decides all images in time $\Oh(b^3f(b))$.
\end{proof}

\paragraph{Isolating the candidates.}
Note that hashing may assign multiple candidates to the same image.
By picking $b$ as a sufficiently large multiple of $\sqrt[3]{t}$ and repeating the hashing $\Oh(\log n)$ times, we isolate each candidate with high probability.
We will also show how to derandomize this idea.

Let $\Cand$ be a set of boxes at level $L$ that contains all occupied boxes.
A box $c\in\Cand$ is \emph{isolated} if no other box of $\Cand$ has the same image.
For an isolated box $c$, \cref{lem:test} reveals whether $c$ is occupied.

If the shifts were independent and uniformly random, two boxes in different blocks would have the same image with probability $b^{-3}$.
Hence, for $b^3\ge2|\Cand|$, every box would be isolated with probability at least $1/2$.
The following lemma achieves this deterministically.

\begin{lemma}\label{lem:isolate}
Suppose that $b^3\ge2|\Cand|$, and consider a subset $\mathcal U$ of $\Cand$.
One can compute, deterministically and in time $\Oh((L/b)^3+b^3\log b)$, a shift $z(q)$ for each block $q$ such that at least half of the boxes in $\mathcal U$ are isolated from $\Cand$.
\end{lemma}

\begin{proof}
For all blocks without boxes of $\Cand$, pick the zero shift, in time $\Oh((L/b)^3)$.
For the remaining blocks, we use the method of conditional expectations and choose the shifts one bit at a time.
Write images and shifts as strings of $e\coloneqq3\log_2b$ bits by concatenating their three coordinates.
Bit $\pi$ of the image of a box is bit $\pi$ of its position $v$ plus bit $\pi$ of the shift $z(q)$ of its block $q$, modulo $2$.
Call an ordered pair $(c,c')\in\mathcal U\times\Cand$ of boxes in different blocks \emph{alive} after $\pi$ bits if the images of $c$ and $c'$ agree in their first $\pi$ bits.
Initially at most $|\mathcal U||\Cand|$ pairs are alive.

For $\pi=1,\dots,e$, we process the blocks in a fixed order and choose bit $\pi$ of the shift of each block in turn.
When we process block $q$, consider the pairs that are alive after $\pi-1$ bits, in which one of the two boxes lies in block $q$ and the other one lies in an already processed block.
For each such pair, the bit of the other block is already fixed, so exactly one of the two choices for the bit of $q$ keeps the pair alive.
Choose the bit that keeps at most half of these pairs alive.
Every pair is considered once for each $\pi$, so the number of alive pairs at least halves with every bit.
After all $e$ bits, at most $|\mathcal U||\Cand|/2^e=|\mathcal U||\Cand|/b^3\le|\mathcal U|/2$ pairs are alive, and these are exactly the pairs of boxes in different blocks with equal images.
Boxes in the same block never share an image.
So at most $|\mathcal U|/2$ boxes of~$\mathcal U$ are not isolated.

It remains to process each bit $\pi$ in time $\Oh(b^3)$.
For every string $P$ of $\pi$ bits, we count the boxes of $\Cand$ and of $\mathcal U$ in already processed blocks whose images start with $P$.
With these $\Oh(2^\pi)\subseteq\Oh(b^3)$ counters, we count the pairs that each choice for block $q$ keeps alive, and afterwards update the counters, in time linear in the number of boxes of $\Cand$ in $q$.
Hence each bit takes time $\Oh(2^\pi+|\Cand|)\subseteq\Oh(b^3)$.
\end{proof}

\noindent We are now ready to prove \cref{thm:reduction}.

\begin{proof}[Proof of \cref{thm:reduction}]
Let $s$ be the smallest power of two with $s\ge n^{3/(3+\delta)}$.
Then $s\le n$, and
\[
 (n/s)^3\le n^{3\delta/(3+\delta)}\le s^\delta.
\]
At level $s$, apply \cref{lem:test} with $b=L=s$.
There is only one block, and the zero shift maps every box to itself, so we learn all occupied boxes at level $s$ in time $\Oh(s^3f(s))$.

Consider a later level $L>s$, and let $\Cand$ be the set of children of the occupied boxes at level~$L/2$.
Let $b$ be the smallest power of two with $b\ge s$ and $b^3\ge2|\Cand|$, or $b=L$ if this power exceeds~$L$.
Since $|\Cand|\le8t$, we have $b^3=\Oh(s^3+t)$.
Since $b\ge s$, we have $(n/b)^3\le(n/s)^3\le s^\delta\le b^\delta$, so \cref{lem:test} applies.
If $b=L$, there is a single block, and one application of \cref{lem:test} with the zero shift decides every box.
Otherwise, let $\mathcal U=\Cand$ be the set of undecided candidates, and repeat the following round until $\mathcal U$ is empty.
Choose shifts by \cref{lem:isolate}, apply \cref{lem:test}, record the answers for the isolated boxes of $\mathcal U$, and remove them from $\mathcal U$.
Every round decides at least half of $\mathcal U$, so there are $\Oh(\log n)$ rounds.
Since $(L/b)^3\le(n/b)^3\le b^\delta$, each round takes time $\Oh(b^3f(b)+(L / b)^3 + b^3\log b) = \Oh(b^3 (f(b)+\log b))$.

At level $n$, the occupied boxes are the triangles, and we output them.
Initial preprocessing including building an adjacency matrix takes time $\Oh(n^2)$.
There are $\Oh(\log n)$ levels, so the total time complexity is
\[
 \Oh\bigl(n^2+(s^3+t)\,(f(\Oh(n))+\log n)\log^2n\bigr)=\tO\Bigl(\bigl(n^{9/(3+\delta)}+t\bigr)f(\Oh(n))\Bigr).\qedhere
\]
\end{proof}

\paragraph{Complexity in terms of \texorpdfstring{$m$}{m}.}
When the time complexity is measured in terms of the number~$m$ of edges in the graph, we apply the standard technique of high-degree-low-degree splitting~\cite{AlonYZ97}.
The dense case is solved by invoking the algorithm of \cref{thm:reduction}, and the remaining cases are handled with trivial algorithms.
To avoid corner cases, we assume that the graph does not contain any isolated vertices and thus $n \in \Oh(m)$.

\begin{lemma}\label{lem:sparse}
Let $p\ge2$, and let $\phi\colon\Z_{>0}\to\Z_{>0}$ be nondecreasing.
If all $t$ triangles of a given $n$-vertex graph can be listed in time $\Oh\bigl((n^p+t)\,\phi(n)\bigr)$, then all $t$ triangles of a given $m$-edge graph can be listed in time $\Oh\bigl((m^{2p/(p+1)}+t)\,(\phi(\Oh(m))+\log m)\bigr)$.
\end{lemma}

\begin{proof}
Sort all adjacency lists.
Let $\Delta\coloneqq\lceil m^{(p-1)/(p+1)}\rceil$ and call a vertex \emph{low} if its degree is at most~$\Delta$.
For every low vertex $u$ and every pair of neighbors of $u$, test by binary search whether the two neighbors are adjacent.
Report each triangle found in this way only if $u$ is its smallest low vertex, so that every triangle with a low vertex is reported exactly once.
This lists every triangle with a low vertex in time $\Oh(m\Delta\log m)$.
At most $2m/\Delta$ vertices are not low.
We list the triangles of the subgraph that they induce with the dense algorithm, in time $\Oh\bigl(((m/\Delta)^p+t)\,\phi(2m/\Delta)\bigr)$.
By the choice of $\Delta$, both $m\Delta$ and $(m/\Delta)^p$ are $\Oh(m^{2p/(p+1)})$, which finishes the proof.
\end{proof}

\noindent We are now ready to prove \cref{thm:listing}.

\begin{proof}[Proof of \cref{thm:listing}]
By the bound of \cref{thm:rect_k_wise_mm} for shape $(n,n,n,n^{1/15})$, the assumption of \cref{thm:reduction} holds with $\delta=1/15$ and $f(s)=s^{o(1)}$.
Since $9/(3+1/15)=135/46$, we can thus list all $t$ triangles of an $n$-vertex graph in time $(n^{135/46}+t)\cdot n^{o(1)}$.
This proves the first bound of \cref{thm:listing}.
\Cref{lem:sparse} with $p=135/46$ turns this into an algorithm that lists all $t$ triangles of an $m$-edge graph in time $(m^{270/181}+t)\cdot m^{o(1)}$, which proves the third bound.
The two bounds with polylogarithmic overhead follow similarly from the bound of \cref{thm:rect_k_wise_mm} for shape $(n,n,n,n^{1/1536})$.
By this bound, the assumption of \cref{thm:reduction} holds with $\delta=1/1536$ and $f(s)=\polylog s$, which gives time $\tO(n^{13824/4609}+t)$, and \cref{lem:sparse} with $p=13824/4609$ turns this into time $\tO(m^{27648/18433}+t)$.
\end{proof}

\section{Deterministic reduction from Exact Triangle}\label{sec:consequences}

In this section we prove that Exact Triangle can be solved deterministically in time $n^{3-1/46+o(1)}\subseteq\Oh(n^{2.979})$ by a reduction to Triangle Listing, which proves \cref{thm:exact}.
Randomized versions of such a reduction are well known; see the reductions of Vassilevska Williams and Xu~\cite{WilliamsX20} and of Bringmann and Gorbachev~\cite{BringmannG25}.
Here we derandomize these reductions.
The idea of choosing a prime $q$ that minimizes the number of triangles whose weight is divisible by $q$ also appears in a reduction by Alman and Vassilevska Williams~\cite[Theorem~17]{AlmanW26}, which targets a different, lopsided all-edges problem.

\begin{proof}[Proof of \cref{thm:exact}]
As explained in \cref{sec:prelims}, we may assume that the graph is $3$-partite with parts $V_1,V_2,V_3$ of size $n$ each.
Let $W\in n^{\Oh(1)}$ bound the absolute values of the weights.
Let $p\coloneqq135/46$, $b\coloneqq\lceil n^{1/46}\rceil$, and $\lambda\coloneqq\lceil\log_2(3W)\rceil\in\Oh(\log n)$.
Let $\mathcal Q$ be the set of the first $b\lambda$ primes.
We find them with a sieve in time $\tO(b)$.
Every prime in $\mathcal Q$ is at most $q_{\max}\in\tO(b)$.

Call a triangle a \emph{false positive} for a prime $q$ if its weight is nonzero but divisible by $q$.
A nonzero triangle weight has absolute value at most $3W$, so it has at most $\lambda$ distinct prime divisors.
Hence every triangle is a false positive for at most $\lambda$ primes, and some prime $q\in\mathcal Q$ has at most $n^3\lambda/(b\lambda)=n^3/b$ false positives.

For a prime $q$, let $N_q$ be the number of triangles whose weight is divisible by $q$.
It is the number~$Z$ of zero-weight triangles plus the number of false positives for $q$.
A prime $q\in\mathcal Q$ that minimizes~$N_q$ has at most $n^3/b$ false positives.

We show that all numbers $N_q$ with $q\in\mathcal Q$ can be computed in total time $\Oh(n^{2.4})$.
To compute~$N_q$, let $A_\alpha$ be the $V_1\times V_2$ adjacency matrix of the edges with weight $\alpha$ modulo $q$, and define $B_\beta$ on $V_2\times V_3$ and $C_\gamma$ on $V_1\times V_3$ in the same way.
For every residue $\gamma$, entry $(i,k)$ of
\[
    M^\gamma\coloneqq\sum_{\alpha\in\fragmentco{0}{q}}A_\alpha B_{(-\gamma-\alpha)\bmod q}
\]
counts the vertices $j$ for which the edges $ij$ and $jk$ exist and their weights add up to $-\gamma$ modulo~$q$.
Thus $N_q=\sum_\gamma\sum_{i,k}C_\gamma[i,k]\cdot M^\gamma[i,k]$.
Each $M^\gamma$ is a sum of $q$ products of $n\times n$ matrices.
By \cref{fact:rmm}, we have $\MM(n,n,n)\in n^{9/4+o(1)}$, so all $N_q$ with $q\in\mathcal Q$ are computed in time
\[
    \Oh\bigl(|\mathcal Q|\cdot q_{\max}^2\cdot\MM(n,n,n)\bigr)\subseteq\tO(b^3)\cdot n^{9/4+o(1)}\subseteq\Oh(n^{2.4}).
\]

Fix the prime $q$ minimizing $N_q$.
If $N_q>n^3/b$, then $Z>0$, and we answer yes.
Otherwise, for every pair of residues $(\alpha,\beta)$, let $G_{\alpha\beta}$ be the graph that keeps the edges of $A_\alpha$, $B_\beta$, and $C_{(-\alpha-\beta)\bmod q}$.
The triangles of the graphs $G_{\alpha\beta}$ are exactly the triangles with weight divisible by $q$, each appearing in exactly one graph $G_{\alpha\beta}$.
We build the $q^2$ graphs and list their triangles with \cref{thm:listing}, in time $(q^2n^p+N_q)\,n^{o(1)}\subseteq(b^2n^p+n^3/b)\,n^{o(1)} \subseteq n^{3-1/46+o(1)}$, and check whether at least one of them has weight $0$.
\end{proof}

\section*{AI disclosure}
The main ideas of this paper, namely an algorithm for rectangular $3$-wise matrix product and the reduction from Triangle Listing to it, were originally discovered by the human authors.
Our first algorithm for rectangular $3$-wise matrix product closely followed the algorithm of Alman, Li, Pant, Pratt, and Williams~\cite{AlmanLPPW26} for the balanced case.
In an interactive conversation with AI, we then obtained the much simpler and faster algorithm presented in \cref{sec:shy,sec:construction}.
Most of the simplifying ideas leading to the proofs presented in these sections are due to AI\@.
The rest of the results (\cref{sec:consequences} and the appendices) are fairly straightforward generalizations of the main body and of results from the literature, and AI worked out their details.
We also used AI to help prepare the final version of the manuscript.
We reviewed all AI-generated content, edited it substantially, and take full responsibility for the content of this paper.

The AI models we used are ChatGPT by OpenAI and Claude by Anthropic.
Access to the OpenAI models was granted through the ``ChatGPT for Academic Researchers'' program.

{\raggedright
\bibliographystyle{plainurl}
\bibliography{refs}}

\appendix
\section{Rectangular \texorpdfstring{$k$}{k}-wise matrix product}\label{app:higher}

In this section we extend the algorithm of \cref{sec:shy} to rectangular $k$-wise matrix product for every $k \ge 2$, which completes the proof of \cref{thm:rect_k_wise_mm}.
The running time stays near-linear in the output size whenever the inner dimension is small enough.
We make no attempt to optimize the constants in this section.

Let $k\ge2$, and let $V_1,\dots,V_{k+1}$ be sets of sizes $n_1,\dots,n_{k+1}$.
For $q\in[k]$, write $V_{-q}\coloneqq\prod_{q'\in[k]\setminus\set{q}}V_{q'}$, and for $x\in V_1\times\dots\times V_k$, write $x_{-q}\in V_{-q}$ for $x$ with its coordinate in $V_q$ removed.
Let
\[
 X^q\in\mathbb R^{V_{-q}\times V_{k+1}}\qquad\text{for }q\in[k].
\]
Our goal is to compute, for all $x\in V_1\times\dots\times V_k$,
\[
 T[x]\coloneqq\sum_{\ell\in V_{k+1}}\ \prod_{q=1}^{k}X^q[x_{-q},\ell].
\]
Bringmann and Slusallek~\cite{BringmannS21} and Alman, Li, Pant, Pratt, and Williams~\cite{AlmanLPPW26} considered the balanced case $n_1=\dots=n_k=n_{k+1}$ of this problem.
For $k=3$, it is the problem of \cref{sec:shy}, with $X^1=Z$, $X^2=Y$, and $X^3=X$.
For $k=2$, it is the product of an $n_1\times n_3$ matrix and an $n_3\times n_2$ matrix.
For a $k$-uniform hypergraph with parts $V_1,\dots,V_{k+1}$, let $X^q$ be the indicator tensor of the hyperedges that avoid $V_q$.
Then for every hyperedge $x$ that avoids $V_{k+1}$, the entry $T[x]$ is the number of $(k+1)$-hypercliques that contain $x$.

\begin{theorem}\label{thm:higher}
For every constant $k\ge2$, there is a constant $c_k\ge 1$ such that the $k$-wise matrix product of shape $(n_1,\dots,n_{k+1})$ with $n_1,\dots,n_k\ge n_{k+1}^{c_k}$ can be computed in time $\tO(N)$, where $N\coloneqq n_1\cdots n_k$.
\end{theorem}

\Cref{thm:higher} with $n_1=\dots=n_k=n$ and $n_{k+1}\le n^{1/c_k}$ proves \cref{thm:rect_k_wise_mm} with $\alpha_k\coloneqq1/c_k$.

The algorithm follows \cref{sec:shy}.
We split each element of $V_1$ into a block and a row and call the elements of $V_2$ columns.
We hash the row-column pairs into buckets with a shy hash function.
In the notation of \cref{sec:shy}, the array $S$ is still computed with matrix products, but $U$ and the correction~$E$ are now computed with $(k-1)$-wise matrix products, which we solve recursively.

For $r\ge2$, write $\MM_r(p_1,\dots,p_{r+1})$ for the time needed to compute an $r$-wise matrix product of shape $(p_1,\dots,p_{r+1})$.
The following lemma is the analogue of \cref{thm:cost}.

\begin{lemma}\label{lem:higher-step}
Let $k\ge3$ and $n_1=AB$, and suppose that an $s$-shy hash function $h\colon[B]\times[n_2]\to[C]$ whose buckets have size at most $R$ is given as a list of its buckets together with the sets $\mathcal B_j$.
Then the $k$-wise matrix product of shape $(n_1,\dots,n_{k+1})$ can be computed in time
\begin{multline*}
 \Oh\bigl(An_{k+1}\cdot\MM_{k-1}(C,n_3,\dots,n_k,BR)+Cn_3\cdots n_k\cdot\MM_2(A,R,n_{k+1})\\
 +An_2\cdot\MM_{k-1}(B,n_3,\dots,n_k,sRn_{k+1})\bigr).
\end{multline*}
\end{lemma}

\begin{proof}
    As in \cref{sec:shy}, identify $V_1$ with $[A]\times[B]$, so that an index $(a,b)\in V_1$ consists of a \emph{block} $a$ and a \emph{row} $b$.
    Identify $V_2$ with $[n_2]$, the set of \emph{columns}, and let $h$ be the given $s$-shy hash function, whose $C$ buckets have at most $R$ pairs each.
    We write a target $x\in V_1\times\dots\times V_k$ as $((a,b),j,y)$ with $y\in V_3\times\dots\times V_k$, and for $q \in \fragmentcc{3}{k}$, we write $y_{-q}$ for $y$ with its coordinate in $V_q$ removed.
Then
\[
 T[(a,b),j,y]=\sum_{\ell\in V_{k+1}}X^1[j,y,\ell]\cdot X^2[(a,b),y,\ell]\cdot\prod_{q=3}^{k}X^q[(a,b),j,y_{-q},\ell].
\]

We fix an order of the pairs of every bucket $c\in[C]$ and write $(b_{c,r},j_{c,r})$ for its $r$-th pair, where $r\in[R]$.

For $a\in[A]$, a bucket $c\in[C]$, $y\in V_3\times\dots\times V_k$, and $\ell\in V_{k+1}$, define
\[
 U[a,c,y,\ell]\coloneqq\sum_{r=1}^{R}X^2[(a,b_{c,r}),y,\ell]\cdot\prod_{q=3}^{k}X^q[(a,b_{c,r}),j_{c,r},y_{-q},\ell].
\]
Write $\mathbf 1[\varphi]$ for $1$ if condition $\varphi$ holds and $0$ otherwise.
For fixed $a$ and $\ell$, we compute $U[a,\cdot,\cdot,\ell]$ as the $(k-1)$-wise matrix product with outer sets $[C],V_3,\dots,V_k$, inner set $[B]\times[R]$, and input arrays
\begin{align*}
 Q^{a,\ell}[y,(b',r)]&\coloneqq X^2[(a,b'),y,\ell],\\
 Q^{a,\ell,q}[c,y_{-q},(b',r)]&\coloneqq\mathbf 1[b_{c,r}=b']\cdot X^q[(a,b'),j_{c,r},y_{-q},\ell]\qquad\text{for }q \in \fragmentcc{3}{k}.
\end{align*}
Only the terms with $b'=b_{c,r}$ survive, so the entry $(c,y)$ of the product is $U[a,c,y,\ell]$.
This takes $An_{k+1}$ products of shape $(C,n_3,\dots,n_k,BR)$.

For a target $((a,b),j,y)$, define
\[
 S[(a,b),j,y]\coloneqq\sum_{\ell\in V_{k+1}}U[a,h(b,j),y,\ell]\cdot X^1[j,y,\ell].
\]
For every fixed $c$ and $y$, the entries $S[(a,b),j,y]$ with $h(b,j)=c$ can be computed as the $2$-wise matrix product of
\[
 U^{c,y}[a,\ell]\coloneqq U[a,c,y,\ell]
 \qquad\text{and}\qquad
 W^{c,y}[(b,j), \ell]\coloneqq X^1[j,y,\ell]
\]
for $(b,j)\in h^{-1}(c)$.
Entry $(a,(b,j))$ of the product for $c=h(b,j)$ and $y$ is $S[(a,b),j,y]$.
This takes $Cn_3\cdots n_k$ products of shape $(A, R, n_{k+1})$.

The pair $(b,j)$ itself contributes exactly $T[(a,b),j,y]$ to $S[(a,b),j,y]$.
Hence, with $c=h(b,j)$, it remains to subtract the \emph{correction}
\[
 E[(a,b),j,y]\coloneqq\sum_{\ell\in V_{k+1}}X^1[j,y,\ell]\cdot\sum_{\substack{r\in[R]\\(b_{c,r},j_{c,r})\ne(b,j)}}X^2[(a,b_{c,r}),y,\ell]\cdot\prod_{q=3}^{k}X^q[(a,b_{c,r}),j_{c,r},y_{-q},\ell]
\]
from each entry to obtain $T[(a,b),j,y]=S[(a,b),j,y]-E[(a,b),j,y]$.
Since $h$ is $s$-shy, every pair of the bucket $c$ other than $(b,j)$ has its row in the set $\mathcal B_j$ of size at most $s$.
To compute $E$, fix~$a$ and $j$, and compute the $(k-1)$-wise matrix product with outer sets $[B],V_3,\dots,V_k$, inner set $\mathcal B_j\times[R]\times V_{k+1}$, and input arrays
\begin{align*}
 L^{a,j}[y,(b',r,\ell)]&\coloneqq X^1[j,y,\ell]\cdot X^2[(a,b'),y,\ell],\\
 L^{a,j,q}[b,y_{-q},(b',r,\ell)]&\coloneqq\mathbf 1[b_{c,r}=b'\text{ and }(b',j_{c,r})\ne(b,j)]\cdot X^q[(a,b'),j_{c,r},y_{-q},\ell]\quad\text{for }q \in \fragmentcc{3}{k},
\end{align*}
where $c=h(b,j)$.
Its entry for $(b,y)$ is $E[(a,b),j,y]$.
This takes $An_2$ products of shape $(B,n_3,\dots,n_k,sRn_{k+1})$.

Every entry of the arrays above is filled in constant time.
Then the rest of the work takes time linear in the sizes of these arrays.
\end{proof}

We are now ready to prove \cref{thm:higher}.

\begin{proof}[Proof of \cref{thm:higher}]
We prove the theorem with $c_2\coloneqq6$ and $c_k\coloneqq(32c_{k-1})^2$ for $k\ge3$, by induction on $k$.
For $k=2$, the task is to multiply an $n_1\times n_3$ matrix by an $n_3\times n_2$ matrix, and \cref{fact:copper} does this in time $\tO(n_1n_2)$, since $n_{k+1}\le\min\set{n_1,n_2}^{1/6}$.

Now let $k\ge3$, $\gamma\coloneqq c_{k-1}\ge6$, and $N\coloneqq n_1\cdots n_k$.
If $n_{k+1}=1$, the trivial algorithm takes time $\Oh(N)$.
Otherwise, let $\mu\coloneqq\lceil\log_2n_{k+1}\rceil$ and $M\coloneqq 2^\mu$, so that $n_{k+1}\le M<2n_{k+1}\le n_{k+1}^2$.
Then every $n_q$ with $q\in[k]$ is at least $n_{k+1}^{c_k}\ge M^{c_k/2}=M^{512\gamma^2}$.

Apply \cref{lem:blocks} with $\sigma=32\gamma$, $\kappa=1$, $p=16\gamma\mu$, and $R=M^6$.
A uniformly random position in a block of size $\sigma$ coincides with a fixed position with probability $1/\sigma$, so
\[
 w=\frac{\sigma-1}{\sigma}+\frac{2}{\sigma}=1+\frac1\sigma.
\]
Since $(1+1/\sigma)^\sigma<e<2^{3/2}$ and $p=\sigma\mu/2$, we have $w^p<2^{3\mu/4}<M$.
Thus $2Rw^p<2M^7<{M^{16\gamma}=2^p}$, so \cref{lem:blocks} is applicable, and the shyness parameter is bounded by $4Rw^p<4M^7$.
Hence there is a $4M^7$-shy hash function $h\colon[B]\times[K]\to[C]$ whose buckets have size $R$, where
\[
 B=2^p=M^{16\gamma},\qquad K=R\cdot2^{(\sigma-1)p}=M^{512\gamma^2-16\gamma+6},\qquad C=2^{\sigma p}=M^{512\gamma^2}.
\]
Since $\sigma^p\le2^{\sigma p}=C$ and $CR=BK$, the construction time is $\tO(\sigma^pR^2+BKR)=\tO(BKR)$.

Since $n_1\ge B$ and $n_2\ge K$, we can pad $V_1$ to a multiple $AB$ of $B$ and $V_2$ to a multiple of $K$, at most doubling $n_1$ and $n_2$.
We split $V_2$ into pieces of size $K$ and apply \cref{lem:higher-step} with $s=4M^7$ to each of the resulting $k$-wise matrix products of shape $(AB,K,n_3,\dots,n_k,n_{k+1})$.
The three kinds of subproblems are solved as follows.
\begin{enumerate}[nosep,label=(\roman*)]
\item The products of shape $(C,n_3,\dots,n_k,BR)$ satisfy the assumption of the theorem for $k-1$, since $BR=M^{16\gamma+6}$ and $\gamma\ge6$, so that $(BR)^\gamma\le M^{17\gamma^2}$ is at most $C,n_3,\dots,n_k$.
\item The products of shape $(A, R, n_{k+1})$ satisfy $n_{k+1}\le M=R^{1/6}$ and $n_{k+1}\le A^{1/6}$, since $A\ge n_1/B\ge M^{512\gamma^2-16\gamma}$, so \cref{fact:copper} computes each of them in time $\tO(AR)$.
\item The products of shape $(B,n_3,\dots,n_k,sRn_{k+1})$ have $sRn_{k+1}\le M^{16}$, and $B,n_3,\dots,n_k$ are at least $M^{16\gamma}$, so they satisfy the assumption of the theorem for $k-1$.
\end{enumerate}
By induction, every subproblem takes time near-linear in its output size.
Since $AB=n_1$ and $CR=BK$, the outputs of the three kinds of subproblems over all pieces of $V_2$ have total sizes
\[
 An_{k+1}\cdot Cn_3\cdots n_k\cdot\frac{n_2}{K}=\frac{Nn_{k+1}}{R},\qquad Cn_3\cdots n_k\cdot AR\cdot\frac{n_2}{K}=N,\qquad An_2\cdot Bn_3\cdots n_k=N,
\]
so, since $n_{k+1}\le R$, all of them are at most $N$.
Constructing the hash function takes time $\tO(BKR)\subseteq\tO(n_1n_2)$, since $BKR=CR^2$ with $C\le n_1$ and $R^2\le n_2$.
Hence, by \cref{lem:higher-step}, the total time complexity is $\tO(N)$.
\end{proof}

\section{Hyperclique Listing}\label{app:hyperclique-listing}

In this section we prove \cref{thm:hyperclique-listing-intro} by combining \cref{thm:rect_k_wise_mm} with the refinement of \cref{sec:listing}.
The arguments follow \cref{sec:listing} very closely.
We make no attempt to optimize the savings in the exponent.

\hypercliquelistingintro*

\noindent For $k=3$ and $h=2$, \cref{thm:hyperclique-listing-intro} concerns Triangle Listing, for which \cref{thm:listing} gives explicit exponents.
For $h=2$ and arbitrary $k \ge 3$, it concerns $k$-Clique Listing, which was for example studied by Chiba and Nishizeki~\cite{ChibaN85}, who designed an algorithm that runs in time $\Oh(m^{k/2})$ (and even in time $\Oh(a^{k-2}m)$, where $a$ is the arboricity); see also~\cite{DalirrooyfardMWX24}.
The problem for higher arity $h>2$ was considered by Abboud, Fischer, and Shechter~\cite[Theorem~3]{AbboudFS24}, though they achieve only polylogarithmic savings over $n^k$.

We first prove the bound in terms of $n$ for $h=k-1$, then handle smaller $h$ by grouping parts, and finally derive the bound in terms of $m$.
By \cref{thm:rect_k_wise_mm}, for every $k\ge2$, every Boolean $k$-wise matrix product of shape $(s,\dots,s,\lfloor s^{\alpha_k}\rfloor)$ can be computed in time $\tO(s^k)$ for some $\alpha_k \in (0, 1]$.

\begin{lemma}\label{lem:hyperclique-listing}
For every constant $k\ge3$, all~$t$ $k$-hypercliques of a $(k-1)$-uniform $k$-partite hypergraph with at most $n$ vertices per part can be listed deterministically in time $\tO(n^{k-\beta_k}+t)$, where ${\beta_k\coloneqq k\alpha_k/(k+\alpha_k)}$.
\end{lemma}

\noindent The proof of \cref{lem:hyperclique-listing} follows \cref{sec:listing} with $k$ coordinates instead of three.
Fix $k\ge3$ until the end of this proof.

\paragraph{Boxes and refinement.}
Let $V_1,\dots,V_k$ be the parts of the hypergraph.
Without loss of generality, we may assume that $n$ is a power of two.
Identify each part with $\fragmentco{0}{n}$.

For a power of two $L\le n$, called a \emph{level}, a \emph{box} at level $L$ is a tuple $c=(c_1,\dots,c_k)\in\fragmentco{0}{L}^k$.
It consists of the vertex tuples $(n/L)\cdot c+r$ with $r\in\fragmentco{0}{n/L}^k$, where vector addition and multiplication by a scalar are taken coordinatewise.
A box is \emph{occupied} if it contains a hyperclique.
A box $c$ at level~$L$ has $2^k$ \emph{children} at level $2L$, which together consist of the same vertex tuples as $c$.
At each level, at most $t$ boxes are occupied.
At level $n$, each box is a vertex tuple, and the occupied boxes are exactly the hypercliques.
As in \cref{sec:listing}, the algorithm determines the occupied boxes level by level, starting from a coarse level $s$ and ending at level $n$.
At level $s$, all $s^k$ boxes are candidates.
At every later level, the candidates are the children of the occupied boxes of the previous level, so there are at most $2^kt$ of them.

\paragraph{Testing many boxes with one query.}
Fix a level $L$ and a power of two $b\le L$.
As in \cref{sec:listing}, write each coordinate of a box as $c_i=q_ib+v_i$ with $0\le v_i<b$.
This splits the boxes into $(L/b)^k$ \emph{blocks} $q=(q_1,\dots,q_k)$ of $b^k$ boxes each, and $v=(v_1,\dots,v_k)$ is the position of the box inside its block.
Every block $q$ receives a shift $z(q)\in\fragmentco{0}{b}^k$, and a box $c=qb+v$ in block $q$ is mapped to the image
\[
 h(c)\coloneqq v\oplus z(q)\in\fragmentco{0}{b}^k,
\]
where $\oplus$ is the bitwise exclusive-or, taken coordinatewise.
Every image receives exactly one box from each block.

\begin{lemma}\label{lem:test-k}
Suppose that $(n/b)^k\le b^{\alpha_k}$.
Given $z$, one can decide for every image $y\in\fragmentco{0}{b}^k$ whether some occupied box has image $y$ in total time $\tO(b^k)$.
\end{lemma}

\begin{proof}
We build an instance of Boolean $k$-wise matrix product whose outer index sets are $k$ copies of $\fragmentco{0}{b}$, and whose inner index set $W$ consists of the pairs $w=(q,r)$ of a block $q$ and an offset $r\in\fragmentco{0}{n/L}^k$.
For $y_i\in\fragmentco{0}{b}$ and $w=(q,r)$, let
\[
 g_i(y_i,w)\coloneqq\bigl(q_ib+(y_i\oplus z_i(q))\bigr)\cdot\frac nL+r_i\ \in V_i .
\]
Thus the tuple $(g_1(y_1,w),\dots,g_k(y_k,w))$ is $(n/L)\cdot c+r$ for the box $c$ of block $q$ with image $y$.
For $i\in[k]$, let $X^i[y_{-i},w]$ be $1$ if the $k-1$ vertices $g_{i'}(y_{i'},w)$ with $i'\ne i$ form a hyperedge, and $0$ otherwise.
This is well defined, since these vertices depend only on $y_{-i}$ and $w$.

Now $\bigwedge_{i=1}^{k}X^i[y_{-i},w]=1$ if and only if the $k$ vertices $g_i(y_i,w)$ form a hyperclique.
This hyperclique lies in the box of block $q$ with image $y$.
Conversely, a hyperclique $(u_1,\dots,u_k)$ in a box of block $q$ with image $y$ arises in this way from $w=(q,r)$ with $r_i=u_i\bmod(n/L)$.
Hence the entry $T[y]$ of the Boolean product is $1$ if and only if some occupied box has image $y$.

The inner index set has $|W|=(L/b)^k(n/L)^k=(n/b)^k\le b^{\alpha_k}$ elements by the assumption of the lemma, so the product has shape $(b,\dots,b,\lfloor b^{\alpha_k}\rfloor)$.
We compute the product in time $\tO(b^k)$.
\end{proof}

\paragraph{Isolating the candidates.}
Let $\Cand$ be a set of boxes at level $L$ that contains all occupied boxes.
A box $c\in\Cand$ is \emph{isolated} if no other box of $\Cand$ has the same image.
For an isolated box $c$, \cref{lem:test-k} reveals whether $c$ is occupied.
\Cref{lem:isolate} carries over to $k$ coordinates.

\begin{lemma}\label{lem:isolate-k}
Suppose that $b^k\ge2|\Cand|$, and consider a subset $\mathcal U$ of $\Cand$.
One can compute, deterministically and in time $\Oh((L/b)^k+b^k\log b)$, a shift $z(q)$ for each block $q$ such that at least half of the boxes in $\mathcal U$ are isolated from $\Cand$.
\end{lemma}

\begin{proof}
The proof of \cref{lem:isolate} applies verbatim, with images and shifts written as strings of $e\coloneqq k\log_2b$ bits.
After all $e$ bits, at most $|\mathcal U||\Cand|/2^e=|\mathcal U||\Cand|/b^k\le|\mathcal U|/2$ pairs are alive, so at most $|\mathcal U|/2$ boxes of $\mathcal U$ are not isolated.
\end{proof}

\noindent We are now ready to prove \cref{lem:hyperclique-listing}.

\begin{proof}[Proof of \cref{lem:hyperclique-listing}]
Let $s$ be the smallest power of two with $s\ge n^{k/(k+\alpha_k)}$.
Then $s\le n$, and
\[
 (n/s)^k\le n^{k\alpha_k/(k+\alpha_k)}\le s^{\alpha_k}.
\]
At level $s$, apply \cref{lem:test-k} with $b=L=s$.
There is only one block, and the zero shift maps every box to itself, so we learn all occupied boxes at level $s$ in time $\tO(s^k)$.

Consider a later level $L>s$, and let $\Cand$ be the set of children of the occupied boxes at level $L/2$.
Let $b$ be the smallest power of two with $b\ge s$ and $b^k\ge2|\Cand|$, or $b=L$ if this power exceeds $L$.
Since $|\Cand|\le2^kt$, we have $b^k=\Oh(s^k+t)$.
Since $b\ge s$, we have $(n/b)^k\le(n/s)^k\le s^{\alpha_k}\le b^{\alpha_k}$, so \cref{lem:test-k} applies.
If $b=L$, there is a single block, and one application of \cref{lem:test-k} with the zero shift decides every box.
Otherwise, let $\mathcal U=\Cand$ be the set of undecided candidates, and repeat the following round until $\mathcal U$ is empty.
Choose shifts by \cref{lem:isolate-k}, apply \cref{lem:test-k}, record the answers for the isolated boxes of $\mathcal U$, and remove them from $\mathcal U$.
Every round decides at least half of $\mathcal U$, so there are $\Oh(\log n)$ rounds.
Since $(L/b)^k\le(n/b)^k\le b^{\alpha_k}$, each round takes time $\tO(b^k+(L/b)^k)=\tO(b^k)$.

At level $n$, the occupied boxes are the hypercliques, and we output them.
There are $\Oh(\log n)$ levels.
Initial preprocessing takes time $\Oh(n^{k-1})$.
Since $k-1\le k^2/(k+\alpha_k)=k-\beta_k$, the total time is
\[
 \tO\bigl(n^{k-1}+s^k+t\bigr)=\tO\bigl(n^{k-\beta_k}+t\bigr).\qedhere
\]
\end{proof}

\noindent For smaller $h$, we group parts, as in the reduction of Ne{\v{s}}et{\v{r}}il and Poljak~\cite{NesetrilP85} from $k$-Clique Detection to Triangle Detection.

\begin{proof}[Proof of \cref{thm:hyperclique-listing-intro}, bound in terms of $n$]
Let $k>h\ge2$, let $g\coloneqq\lfloor k/(h+1)\rfloor\ge1$, so that $k=(k\bmod(h+1))+g(h+1)$, and let $\eps_h\coloneqq\beta_{h+1}/(2h+2)$.
We fix the vertices in $k\bmod(h+1)$ parts and group the remaining parts into $h+1$ groups of $g$ parts each.
Every group becomes a single part whose vertices are the $g$-tuples with one vertex in each part of the group, and $h$ tuples from distinct groups form a hyperedge if all $h$-element subsets of their union with the fixed vertices are hyperedges.
The $(h+1)$-hypercliques of this $h$-uniform hypergraph with at most $n^g$ vertices per part are exactly the $k$-hypercliques that contain the fixed vertices, and we list them with \cref{lem:hyperclique-listing} for $h+1$ in place of $k$.
There are at most $n^{k\bmod(h+1)}$ choices of the fixed vertices, and every $k$-hyperclique is listed for exactly one of them.
For each choice, building the hypergraph takes time $\Oh(n^{gh})$, and listing its $t'$ hypercliques takes time $\tO((n^g)^{h+1-\beta_{h+1}}+t')$.
Since $n^{k\bmod(h+1)}\cdot n^{gh}=n^{k-g}$ and $n^{k\bmod(h+1)}\cdot(n^g)^{h+1-\beta_{h+1}}=n^{k-g\beta_{h+1}}$, the total time is $\tO(n^{k-g\beta_{h+1}}+t)$.
Since $k/(h+1)\ge1$, we have $g\ge k/(2h+2)$, so $g\beta_{h+1}\ge\eps_hk$, and the time is $\tO(n^{(1-\eps_h)k}+t)$.
\end{proof}

\paragraph{Complexity in terms of \texorpdfstring{$m$}{m}.}
As in \cref{sec:listing}, we can also measure the running time in terms of the number~$m$ of hyperedges.
We solve this setting using high-degree-low-degree splitting~\cite{AlonYZ97}.
Consider an $h$-uniform hypergraph, where $1\le h<k$.
To avoid corner cases, we assume that the hypergraph does not contain any isolated vertices and thus $n \in \Oh(m)$.
The \emph{degree} of a vertex is the number of hyperedges that contain it, so the degrees sum to $hm$.
For $h\ge2$, the \emph{link} of a vertex $u$ is the $(h-1)$-uniform hypergraph on the other vertices whose hyperedges are the sets $e\setminus\set{u}$ for the hyperedges $e$ with~$e\ni u$.
A set $S$ of $k-1$ vertices other than $u$ forms a $k$-hyperclique together with $u$ if and only if $S$ is a $(k-1)$-hyperclique of the link of $u$ and all $h$-element subsets of~$S$ are hyperedges.
We first show the standard analogue of the $\Oh(m^{3/2})$ bound for triangles.

\begin{lemma}\label{lem:sparse-trivial}
For all constants $h \ge 1$ and $k > h$, all $k$-hypercliques of an $h$-uniform hypergraph with~$m$ hyperedges can be listed deterministically in time $\tO(m^{k/h})$.
\end{lemma}

\begin{proof}
We use induction on $h$.
For $h=1$, the hyperedges are single vertices, and the hypercliques are the $\Oh(m^k)$ sets of $k$ of these vertices.

Let $h\ge2$.
Sort the hyperedges, so that we can test by binary search whether $h$ given vertices form a hyperedge, and store for every vertex the hyperedges that contain it.
Let $\Delta\coloneqq\lceil m^{(h-1)/h}\rceil$ and call a vertex \emph{low} if its degree is at most~$\Delta$.
For every low vertex $u$, list the $(k-1)$-hypercliques~$S$ of its link by induction, and report $S\cup\set{u}$ whenever all $h$-element subsets of $S$ are hyperedges and $u$ is the smallest low vertex of $S\cup\set{u}$, so that every hyperclique with a low vertex is reported exactly once.
This lists every hyperclique with a low vertex in time
\[
 \tO\Bigl(\sum_{u\text{ low}}\deg(u)^{(k-1)/(h-1)}\Bigr)\subseteq\tO\Bigl(\Delta^{(k-h)/(h-1)}\sum_u\deg(u)\Bigr)=\tO\bigl(\Delta^{(k-h)/(h-1)}m\bigr)=\tO(m^{k/h}).
\]
At most $hm/\Delta$ vertices are not low, and we test all $k$-element sets of them in time $\tO((m/\Delta)^k)=\tO(m^{k/h})$.
\end{proof}

The bound in terms of $n$ improves the dependence on $m$ in \cref{lem:sparse-trivial} by a polynomial factor, which completes the proof of \cref{thm:hyperclique-listing-intro}.

\begin{proof}[Proof of \cref{thm:hyperclique-listing-intro}, bound in terms of $m$]
We proceed as in the proof of \cref{lem:sparse-trivial}, with a smaller degree threshold and with the bound in terms of $n$ for the vertices that are not low.
Let $\eps\coloneqq\eps_hk$, so that the~$t$ $k$-hypercliques of an $h$-uniform $k$-partite hypergraph with at most $n$ vertices per part can be listed in time $\tO(n^{k-\eps}+t)$.
Let $\theta\coloneqq\eps/(2kh)$ and $\Delta\coloneqq\lceil m^{(h-1)/h-\theta}\rceil$, and call a vertex low if its degree is at most $\Delta$.
For every low vertex $u$, we list the $(k-1)$-hypercliques of its link with \cref{lem:sparse-trivial}.
As in the proof of \cref{lem:sparse-trivial}, this lists every hyperclique with a low vertex in time $\tO(\Delta^{(k-h)/(h-1)}m)\subseteq\tO(m^{k/h-\theta/(h-1)})$.
At most $hm/\Delta\in\Oh(m^{1/h+\theta})$ vertices are not low.
We list the hypercliques of the subhypergraph that they induce with the bound in terms of $n$, in time
\[
 \tO\bigl(m^{(1/h+\theta)(k-\eps)}+t\bigr)\subseteq\tO\bigl(m^{k/h-\eps/(2h)}+t\bigr),
\]
since $(1/h+\theta)(k-\eps)\le k/h+k\theta-\eps/h$ and $k\theta=\eps/(2h)$.
This proves the bound with ${\eps_{k,h}\coloneqq\theta/(h-1)\le\eps/(2h)}$.
\end{proof}

\section{Weighted hypercliques}\label{app:weighted}

In this section we use \cref{thm:hyperclique-listing-intro} to solve weighted hyperclique problems by generalizing the reduction from Exact Triangle to Triangle Listing in \cref{sec:consequences}.
We make no attempt to optimize the savings in the exponent.

Fix constants $k>h\ge2$.
Consider an $n$-vertex $h$-uniform hypergraph in which every hyperedge~$e$ has an integer weight $w(e)$ of absolute value at most $n^{\Oh(1)}$.
The weight of a $k$-hyperclique is the total weight of its $\binom kh$ hyperedges.
In \emph{Exact $k$-Hyperclique}, the task is to decide whether some $k$-hyperclique has weight $0$.
In \emph{Minimum-Weight $k$-Hyperclique}, the task is to compute the minimum weight of a $k$-hyperclique.

Additionally, we consider the min-plus analogue of the $(k-1)$-wise matrix product.
In \emph{$(k-1)$-Wise Min-Plus Product}, we are given sets $V_1,\dots,V_k$ of size $n$ each and, for every $q\in[k-1]$, an integer array $X^q\in\Z^{V_{-q}\times V_k}$ with entries of absolute value at most $n^{\Oh(1)}$, where $V_{-q}\coloneqq\prod_{q'\in[k-1]\setminus\set{q}}V_{q'}$.
The task is to compute, for all $x\in V_1\times\dots\times V_{k-1}$,
\[
 D[x]\coloneqq\min_{\ell\in V_k}\ \sum_{q=1}^{k-1}X^q[x_{-q},\ell].
\]
For $k=3$, these three problems are Exact Triangle, Minimum-Weight Triangle, and Min-Plus Product.

\begin{theorem}\label{thm:weighted}
    For all constants $k>h\ge2$, there is a constant $\eps>0$ such that Exact $k$-Hyperclique and Minimum-Weight $k$-Hyperclique in $h$-uniform hypergraphs, as well as $(k-1)$-Wise Min-Plus Product, can be solved deterministically in time $\Oh(n^{k-\eps})$.\footnote{For $k>2h$, the result for Exact $k$-Hyperclique and Minimum-Weight $k$-Hyperclique in $h$-uniform hypergraphs was already known~\cite{AbboudBDN18,Fischer26}.}
\end{theorem}

\noindent The remainder of this section is devoted to the proof of this theorem.

As explained in \cref{sec:prelims}, we may assume that the hypergraphs are $k$-partite with parts $V_1,\dots,V_k$ of size $n$ each.

For $h<k-1$, let $g\coloneqq\lfloor k/(h+1)\rfloor$.
As in the proof of \cref{thm:hyperclique-listing-intro} in \cref{app:hyperclique-listing}, we fix one vertex in each of $k\bmod(h+1)$ parts and group the remaining parts into $h+1$ groups of $g$ parts each.
Each hyperedge of the new hypergraph consists of tuples from all groups but one.
Every original hyperedge $e$ meets at most $h$ of the $h+1$ groups; let $i(e)$ be the first group that $e$ does not meet.
Add the weight of $e$ to every new hyperedge that contains $e$ and avoids group $i(e)$.
Every new hyperclique that contains $e$ has exactly one such hyperedge, so every hyperclique keeps its weight.
This reduces both problems to their versions for $(h+1)$-hypercliques in $h$-uniform hypergraphs with~$n^g$ vertices per part, one instance for every choice of the fixed vertices.
Hence it suffices to prove \cref{thm:weighted} for $h=k-1$, so from now on, we can assume that the hypergraph is $(k-1)$-uniform.

The proof follows the familiar chain of reductions for triangles.
Listing gives Exact $k$-Hyperclique by hashing the weights modulo a prime, as in \cref{sec:consequences}.
Splitting the parts into small groups gives the answer for every hyperedge separately.
Exposing the bits of the weights one at a time then gives the $(k-1)$-Wise Min-Plus Product, and Minimum-Weight $k$-Hyperclique is a special case.
All these reductions mimic similar reductions for graphs in the literature~\cite{WilliamsW18,WilliamsX20}; virtually no new ideas are required to obtain the results of this section.

\begin{lemma}\label{lem:exact-hyperclique}
For every constant $k\ge3$, there is a constant $\eps>0$ such that Exact $k$-Hyperclique in $(k-1)$-uniform hypergraphs can be solved deterministically in time $\Oh(n^{k-\eps})$.
\end{lemma}

\begin{proof}
The derandomization of \cref{sec:consequences} needs the number of hypercliques with weight divisible by a prime.
We count hypercliques with \cref{thm:rect_k_wise_mm}.
By \cref{thm:rect_k_wise_mm} there is a constant $\alpha_{k-1} \in (0, 1]$ such that every $(k-1)$-wise matrix product of shape $(n,\dots,n,\lfloor n^{\alpha_{k-1}}\rfloor)$ with entries in $\set{0,1}$ can be computed in time $\tO(n^{k-1})$.
Split $V_k$ into $\lceil n/\lfloor n^{\alpha_{k-1}}\rfloor\rceil$ pieces of size at most $n^{\alpha_{k-1}}$, and for $i\in[k-1]$, let $X^i$ be the indicator tensor of the hyperedges that avoid $V_i$.
For every piece, summing the entries~$T[x]$ of the product over the hyperedges $x$ that avoid $V_k$ counts the hypercliques whose vertex in $V_k$ lies in the piece.
Thus all $k$-hypercliques of a $(k-1)$-uniform hypergraph with $n$ vertices per part are counted in time $\tO(n^{k-\alpha_{k-1}})$.

Let $W\in n^{\Oh(1)}$ bound the absolute values of the weights, so that every hyperclique has weight of absolute value at most $kW$.
Let $\mu\coloneqq k\eps_{k-1}$, so that \cref{thm:hyperclique-listing-intro} with $h=k-1$ lists the~$t$ $k$-hypercliques of a $(k-1)$-uniform hypergraph with $n$ vertices per part in time $\tO(n^{k-\mu}+t)$.
Let $\gamma\coloneqq\min\set{\alpha_{k-1},\mu}/(2k)$, and let $b\coloneqq\lceil n^\gamma\rceil$ and $\lambda\coloneqq\lceil\log_2(kW)\rceil\in\Oh(\log n)$.
Let $\mathcal Q$ be the set of the first $b\lambda$ primes.
We find them with a sieve in time $\tO(b)$, and every prime in $\mathcal Q$ is at most $q_{\max}\in\tO(b)$.

As in \cref{sec:consequences}, call a hyperclique a \emph{false positive} for a prime $q$ if its weight is nonzero but divisible by $q$.
Every hyperclique is a false positive for at most $\lambda$ primes, so some prime $q\in\mathcal Q$ has at most $n^k/b$ false positives.
For a prime $q$, let $N_q$ be the number of hypercliques whose weight is divisible by $q$.
It is the number $Z$ of zero-weight hypercliques plus the number of false positives for~$q$.
A prime $q\in\mathcal Q$ that minimizes $N_q$ has at most $n^k/b$ false positives.

For a prime $q$ and residues $\rho_1,\dots,\rho_k$ modulo $q$ with $\rho_1+\dots+\rho_k\equiv0\pmod q$, let $H_\rho$ be the hypergraph that keeps, for every $i\in[k]$, the hyperedges that avoid $V_i$ and have weight $\rho_i$ modulo $q$.
The hypercliques of the $q^{k-1}$ hypergraphs $H_\rho$ are exactly the hypercliques with weight divisible by~$q$, each appearing in exactly one hypergraph $H_\rho$.
Counting the hypercliques of every $H_\rho$ as above, we compute all $N_q$ with $q\in\mathcal Q$ in time $|\mathcal Q|\cdot q_{\max}^{k-1}\cdot\tO(n^{k-\alpha_{k-1}})=\tO(b^kn^{k-\alpha_{k-1}})$.

Fix the prime $q$ minimizing $N_q$.
If $N_q>n^k/b$, then $Z>0$, and we answer yes.
Otherwise, we list the hypercliques of all $H_\rho$ with \cref{thm:hyperclique-listing-intro}, in time $q^{k-1}\cdot\tO(n^{k-\mu})+\tO(N_q)=\tO(b^{k-1}n^{k-\mu}+n^k/b)$, and check whether at least one of them has weight $0$.
By the choice of $\gamma$, the total time is $\tO(n^{k-\alpha_{k-1}/2}+n^{k-\mu/2}+n^{k-\gamma})\subseteq\Oh(n^{k-\gamma/2})$.
\end{proof}

In \emph{All-Hyperedge Exact $k$-Hyperclique}, the task is to decide, for every hyperedge $x$ that avoids $V_k$, whether $x$ lies in some zero-weight $k$-hyperclique.

\begin{lemma}\label{lem:all-exact}
For every constant $k\ge3$, there is a constant $\eps>0$ such that All-Hyperedge Exact $k$-Hyperclique in $(k-1)$-uniform hypergraphs can be solved deterministically in time $\Oh(n^{k-\eps})$.
\end{lemma}

\begin{proof}
Let $\eps$ be the constant of \cref{lem:exact-hyperclique}.
We first show how to find a zero-weight hyperclique if there is one.
To this end, we repeatedly split a part into two halves and keep a half for which \cref{lem:exact-hyperclique} still answers yes, until every part has a single vertex.
This takes $\Oh(k\log n)$ calls, so a zero-weight hyperclique of a hypergraph with $n$ vertices per part can be found in time $\tO(n^{k-\eps})$.

Let $s\coloneqq\lceil n^{1/k}\rceil$, and split every part into $\lceil n/s\rceil$ groups of at most $s$ vertices.
For every choice of one group in each part, consider the subhypergraph induced by the $k$ chosen groups, and repeat the following step until the subhypergraph has no zero-weight hyperclique.
Find a zero-weight hyperclique in it, report its hyperedge $x$ that avoids $V_k$, and delete $x$ from the hypergraph.

Every search either ends the loop for its choice of groups or deletes one of the at most $n^{k-1}$ hyperedges that avoid $V_k$.
Hence there are at most $\lceil n/s\rceil^k+n^{k-1}\in\Oh(n^{k-1})$ searches, each taking time $\tO(s^{k-\eps})=\tO(n^{1-\eps/k})$.
The total time is $\tO(n^{k-\eps/k})\subseteq\Oh(n^{k-\eps/(2k)})$.
\end{proof}

We are now ready to prove \cref{thm:weighted}.

\begin{proof}[Proof of \cref{thm:weighted}]
\Cref{lem:exact-hyperclique} solves Exact $k$-Hyperclique.

For the $(k-1)$-Wise Min-Plus Product, let $W\in n^{\Oh(1)}$ bound the absolute values of the entries.
Adding $W$ to every entry changes every $D[x]$ by $(k-1)W$, so we may assume that all entries lie in $\fragmentcc{0}{2W}$.
Let $J\coloneqq\lceil\log_2(2W+1)\rceil\in\Oh(\log n)$.
For $j \in \fragmentcc{0}{J}$, let $X^q_j\coloneqq\lfloor X^q/2^j\rfloor$, taken entrywise, and let $D^{(j)}$ be the $(k-1)$-Wise Min-Plus Product of these arrays.
In particular, $D^{(J)}=0$ and $D^{(0)}=D$.

Let $j \in \fragmentcc{1}{J}$.
Every integer $a\ge0$ satisfies $\lfloor a/2^{j-1}\rfloor\in\set{2\lfloor a/2^j\rfloor,2\lfloor a/2^j\rfloor+1}$.
Hence every $\ell\in V_k$ has $\sum_qX^q_{j-1}[x_{-q},\ell]\ge2\sum_qX^q_j[x_{-q},\ell]\ge2D^{(j)}[x]$, and an $\ell$ that attains $D^{(j)}[x]$ has $\sum_qX^q_{j-1}[x_{-q},\ell]\le2D^{(j)}[x]+k-1$.
So $D^{(j-1)}[x]=2D^{(j)}[x]+i_x$, where $i_x$ is the smallest $i\in\fragmentco{0}{k}$ for which some $\ell$ has $\sum_qX^q_{j-1}[x_{-q},\ell]=2D^{(j)}[x]+i$.

Given $D^{(j)}$ and $i$, we decide this condition for all $x$ with one call of \cref{lem:all-exact}.
Take the complete $(k-1)$-uniform hypergraph with parts $V_1,\dots,V_k$.
For $q\in[k-1]$, the hyperedge that avoids $V_q$ and consists of $x_{-q}$ and $\ell$ gets weight $X^q_{j-1}[x_{-q},\ell]$.
The hyperedge $x$ that avoids $V_k$ gets weight $-(2D^{(j)}[x]+i)$.
Then $x$ lies in a zero-weight hyperclique if and only if the condition holds.
Over all $j$ and $i$, this takes $kJ=\Oh(\log n)$ calls of \cref{lem:all-exact}.

Minimum-Weight $k$-Hyperclique is a trivial consequence of $(k-1)$-Wise Min-Plus Product.
\end{proof}

\section{Randomized algorithms for real-valued inputs}\label{app:randomized}

In this section we show that \cref{thm:listing} gives randomized algorithms for Exact Triangle, APSP, and 3SUM with \emph{real} inputs; see also~\cite{AlmanW26}.
We make no attempt to optimize the savings in the exponent.
Throughout this section, we work in the Real RAM model extended by comparisons of real numbers.

\subsection{Exact Triangle and APSP}\label{sec:real-exact-apsp}

In \emph{Real Exact Triangle}, we are given an $n$-vertex graph with real edge weights (as explained in \cref{sec:prelims}, we may assume that it is $3$-partite), and the task is to decide whether some triangle has total weight $0$.
In \emph{Real APSP}, we are given a directed graph with $n$ vertices, real edge weights, and no negative cycles, and the task is to compute the distances between all pairs of vertices.

For Real Exact Triangle and Real APSP, we follow Chan, Vassilevska Williams, and Xu~\cite{ChanWX22}, who reduced them to sparse triangle problems using Fredman's trick~\cite{Fredman76} and random sampling.
We use the following intermediate problem.
In \emph{Threshold Min-Plus Product}, we are given sets $V_1,V_2,V_3$ of size $n$ each and real matrices $A\in\mathbb R^{V_1\times V_2}$, $B\in\mathbb R^{V_2\times V_3}$, and $T\in\mathbb R^{V_1\times V_3}$, and the task is to compute, for all $(i,k)\in V_1\times V_3$,
\[
 D[i,k]\coloneqq\min\set{A[i,j]+B[j,k] : j\in V_2,\ A[i,j]+B[j,k]\ge T[i,k]},
\]
where $\min\emptyset\coloneqq\infty$; see~\cite{ChanWX22}.
We solve it by a reduction to Triangle Listing.

\begin{lemma}\label{lem:threshold-randomized}
There is a constant $\eps>0$ such that Threshold Min-Plus Product can be solved by a randomized algorithm that is always correct and runs in expected time $\Oh(n^{3-\eps})$.
\end{lemma}

\begin{proof}
Let $\delta\coloneqq3/46$, so that by \cref{thm:listing}, all $t$ triangles of a graph with $n$ vertices per part can be listed in time $n^{3-\delta+o(1)}+t^{1+o(1)}$.
Let $s\coloneqq\lceil n^{\delta/7}\rceil$.
We construct $\Oh(s^6)$ graphs with at most $n$ vertices per part, whose expected total number of triangles is $\Oh(n^3/s)$, such that their triangles determine the answer.
Let $h\coloneqq s^2$ and write $S[i,j,k]\coloneqq A[i,j]+B[j,k]$.

\paragraph{Windows.}
For a pair $(i,k)\in V_1\times V_3$, order $V_2$ by $S[i,j,k]$ and break ties according to indices in $V_2$; we write $j\prec_{ik}j'$ if $j$ comes before $j'$ in this order.
We call $j\in V_2$ \emph{low} for $(i,k)$ if $S[i,j,k]<T[i,k]$, and \emph{high} otherwise.
The low elements come before the high ones, and $D[i,k]$ is $S[i,j,k]$ for the first high element $j$, or $\infty$ if there is none.
Let $P$ be a set of $s$ independent uniformly random elements of $V_2$, which we call \emph{pivots}.
For a pair $(i,k)$, let $\ell_{ik}$ be the last low pivot and $u_{ik}$ the first high pivot, where $\ell_{ik}=\bot$ or $u_{ik}=\bot$ if there is none.
We compute $\ell_{ik}$ and $u_{ik}$ for all pairs $(i, k)$ in total time $\Oh(sn^2)$.
The \emph{window} $C_{ik}$ is the set of all $j\in V_2$ with $\ell_{ik}\prec_{ik}j\prec_{ik}u_{ik}$, where comparisons with $\bot$ count as true.
The set $C_{ik}$ contains no pivot, and the first high element is $u_{ik}$ or lies in $C_{ik}$.

For $r\ge1$, the $r$-th high element lies in $C_{ik}$ only if none of the first $r$ high elements is a pivot, which happens with probability at most $(1-r/n)^s\le e^{-rs/n}$.
The same holds for the $r$-th last low element.
Hence $C_{ik}$ has expected size at most $2\sum_{r\ge1}e^{-rs/n}\in\Oh(n/s)$.

\paragraph{Certified comparisons.}
For distinct $j,q\in V_2$, we have $S[i,j,k]<S[i,q,k]$ if and only if $A[i,j]-A[i,q]<B[q,k]-B[j,k]$.
For $q\in P$ and $j\in V_2\setminus\set{q}$, let $L_{q,j}$ be the list of the $2n$ numbers $x^q_{ij}\coloneqq A[i,j]-A[i,q]$ for $i\in V_1$ and $y^q_{jk}\coloneqq B[q,k]-B[j,k]$ for $k\in V_3$, sorted so that, on ties, $x^q_{ij}$ comes before $y^q_{jk}$ if and only if $j<q$.
Then $j\prec_{ik}q$ if and only if $x^q_{ij}$ comes before $y^q_{jk}$ in $L_{q,j}$.
We sort these $\Oh(sn)$ lists in time $\Oh(sn^2\log n)$.
We cut every list into $h$ buckets of at most $\lceil2n/h\rceil$ consecutive entries, numbered from $0$ to $h-1$ from left to right, and let $\bar x^q_{ij}$ and $\bar y^q_{jk}$ be the indices of the buckets that contain $x^q_{ij}$ and $y^q_{jk}$.
If $\bar x^q_{ij}<\bar y^q_{jk}$, then $j\prec_{ik}q$, and if $\bar x^q_{ij}>\bar y^q_{jk}$, then $q\prec_{ik}j$; in both cases, we say that the comparison of $j$ and $q$ is \emph{certified} for $(i,k)$.
Let $U_{q,j}$ be the set of pairs $(i,k)$ with $\bar x^q_{ij}=\bar y^q_{jk}$, for which the comparison is not certified.
Since $h\le2n$, a bucket with $m$ entries has $m\le4n/h$ and contributes at most $m^2/4\le mn/h$ pairs to $U_{q,j}$, so $|U_{q,j}|\le2n^2/h$.

\paragraph{Listing the windows.}
Let $\tilde C_{ik}$ be the set of $j\in V_2\setminus\set{\ell_{ik},u_{ik}}$ for which the buckets certify neither $j\prec_{ik}\ell_{ik}$ nor $u_{ik}\prec_{ik}j$, that is, with $\ell\coloneqq\ell_{ik}$ and $u\coloneqq u_{ik}$,
\[
 \bar y^\ell_{jk}\le\bar x^\ell_{ij}
 \qquad\text{and}\qquad
 \bar x^u_{ij}\le\bar y^u_{jk},
\]
where a condition with $\bot$ is dropped.
Since certified comparisons are correct, $C_{ik}\subseteq\tilde C_{ik}$.
\mbox{Every} $j\in\tilde C_{ik}\setminus C_{ik}$ satisfies $j\prec_{ik}\ell_{ik}$ or $u_{ik}\prec_{ik}j$ without this comparison being certified, so ${(i,k)\in U_{\ell_{ik},j}\cup U_{u_{ik},j}}$.
Hence the total size $t\coloneqq\sum_{i,k}|\tilde C_{ik}|$ satisfies
\[
 t\le\sum_{i,k}|C_{ik}|+\sum_{q\in P}\sum_{j\in V_2\setminus\set{q}}|U_{q,j}|\le\sum_{i,k}|C_{ik}|+\frac{2sn^3}{h},
\]
so $t$ has expectation $\Oh(n^3/s)$.

For a pair $(\ell,u)\in(P\cup\set\bot)^2$ and $b,b'\in\fragmentco0h$, let $G$ be the graph with parts $V_1$, $V_2\setminus\set{\ell,u}$, and $V_3$ and the edges
\[
 \begin{aligned}
  &ik&&\text{if }\ell_{ik}=\ell\text{ and }u_{ik}=u,\\
  &ij&&\text{if }\bar x^\ell_{ij}=b\text{ and }\bar x^u_{ij}=b',\\
  &jk&&\text{if }\bar y^\ell_{jk}\le b\text{ and }b'\le\bar y^u_{jk},
 \end{aligned}
\]
where the conditions on $ij$ and $jk$ that involve $\bot$ are dropped.
If $\ell=\bot$, we only take $b=0$, and if $u=\bot$, we only take $b'=0$.
Every triple $(i,j,k)$ with $j\in\tilde C_{ik}$ is a triangle of exactly one of these graphs, and every triangle arises in this way.
There are at most $(s+1)^2h^2\le4s^6$ graphs.
We build them in time $\Oh(s^6n^2)$, and they have $t$ triangles in total.
Given the triangles, $D[i,k]$ is the minimum of $S[i,j,k]$ over the $j\in\tilde C_{ik}\cup(\set{u_{ik}}\setminus\set\bot)$ with $S[i,j,k]\ge T[i,k]$, or $\infty$ if there is none.
This is correct for every choice of the pivots, since the first high element is $u_{ik}$ or lies in $C_{ik}\subseteq\tilde C_{ik}$.

\paragraph{Running time.}
Finding all $\ell_{ik}$ and $u_{ik}$ and sorting the lists takes time $\tO(sn^2)$, building the graphs takes time $\Oh(s^6n^2)$, and computing all $D[i,k]$ from the triangles takes time $\Oh(n^2+t)$.
Listing the triangles of all graphs with \cref{thm:listing} takes time
\[
 \Oh(s^6)\cdot n^{3-\delta+o(1)}+t\cdot n^{o(1)}\subseteq n^{3-\delta/7+o(1)}+t\cdot n^{o(1)}.
\]
Since $s^6n^2\in\Oh(n^{2+6\delta/7})$ and $t$ has expectation $\Oh(n^3/s)\subseteq\Oh(n^{3-\delta/7})$, the expected total time is $n^{3-\delta/7+o(1)}\subseteq\Oh(n^{3-\eps})$ for $\eps\coloneqq\delta/8$.
\end{proof}

\noindent We are now ready to prove the results for Real Exact Triangle and Real APSP.

\begin{theorem}\label{thm:randomized-exact-apsp}
There is a constant $\eps>0$ such that Real Exact Triangle and Real APSP can be solved by randomized algorithms that are always correct and run in expected time $\Oh(n^{3-\eps})$.
\end{theorem}

\begin{proof}
Let $\eps$ be the constant of \cref{lem:threshold-randomized}.
For Real Exact Triangle, let the parts be $V_1,V_2,V_3$, and let $W\coloneqq1+\sum_e|w(e)|$.
We add every missing edge between two parts with weight $W$.
A triangle that contains a new edge has weight at least $W-\sum_e|w(e)|>0$, so this creates no new zero-weight triangle.
Let $A$, $B$, and $C$ be the matrices of the weights of the edges between $V_1$ and~$V_2$, between~$V_2$ and $V_3$, and between $V_1$ and $V_3$, respectively.
Then some triangle has weight $0$ if and only if $D[i,k]=-C[i,k]$ for some $(i,k)$, where $D$ is the Threshold Min-Plus Product of $A$, $B$, and $T\coloneqq-C$.
Thus Real Exact Triangle can be solved in expected time $\Oh(n^{3-\eps})$.

Real APSP is fine-grained equivalent to computing the Min-Plus Product of two $n\times n$ real matrices~\cite{FischerM71}.
The Min-Plus Product of two real matrices $A$ and $B$ is their Threshold Min-Plus Product with $T[i,k]\coloneqq\min_jA[i,j]+\min_jB[j,k]$, since $T[i,k]\le A[i,j]+B[j,k]$ for all $j$.
\end{proof}

\subsection{3SUM}

In \emph{Real 3SUM}, we are given a set $A$ of $n$ real numbers, and the task is to decide whether some $a,b,c\in A$ satisfy $a+b+c=0$.

\begin{theorem}\label{thm:randomized-3sum}
There is a constant $\eps>0$ such that Real 3SUM can be solved by a randomized algorithm that runs in time $\Oh(n^{2-\eps})$ and is correct with probability at least $1 - n^{-c}$ for any prescribed constant $c$.
\end{theorem}

\begin{proof}
In \emph{Real Convolution 3SUM}, we are given real numbers $a_i$ for $i\in\fragmentcc{-n}{n}$, and the task is to decide whether some $i,j,k\in\fragmentcc{-n}{n}$ with $i+j+k=0$ satisfy $a_i+a_j+a_k=0$.
Fischer, Polak, and Schmidt~\cite[Theorem~4.1]{FischerPS26} gave a randomized reduction showing that an $\Oh(n^{2-\eps})$-time algorithm for Real Convolution 3SUM yields an $\Oh(n^{2-\Omega(\eps^2)})$-time algorithm for Real 3SUM; the reduction is correct with probability at least $1-n^{-c}$ for any prescribed constant $c$.
Vassilevska Williams and Williams~\cite{WilliamsW13} gave a deterministic reduction from Convolution 3SUM to Exact Triangle such that an $\Oh(n^{3-\eps})$-time algorithm for the latter yields an $\Oh(n^{2-\eps'})$-time algorithm for the former, for some $\eps'>0$.
Their reduction also works with real inputs~\cite{FischerPS26}.
We combine both reductions with the algorithm for Real Exact Triangle of \cref{thm:randomized-exact-apsp} to solve Real 3SUM in truly subquadratic time.
\end{proof}

\end{document}